\documentclass[11pt]{amsart}
\usepackage[a4paper,margin=25mm]{geometry}
\usepackage{amsmath,amssymb,amsthm,mathtools,array,booktabs,microtype,mathrsfs}
\usepackage[colorlinks=true,linkcolor=blue,citecolor=blue,urlcolor=blue]{hyperref}
\hypersetup{pdftitle={Plane waves from commuting observables},pdfauthor={Jonathan Holland and George Sparling}}
\allowdisplaybreaks[2]
\newcommand{\R}{\mathbb R}
\newcommand{\C}{\mathbb C}
\newcommand{\HH}{\mathcal H}
\newcommand{\Ham}{\operatorname{Ham}}
\newcommand{\Span}{\operatorname{span}}
\newcommand{\A}{\mathcal A}
\newcommand{\OO}{\mathcal O}
\newcommand{\FF}{\mathcal F}
\newcommand{\Heis}{\mathsf H}
\newcommand{\VF}{\mathbb T_{\R}}
\newcommand{\OmF}{\Omega_{\mathrm F}}
\newcommand{\AF}{A_G^{\mathrm F}}
\newcommand{\sF}{s_{\mathrm F}}
\newcommand{\Lag}{\operatorname{Lag}}

\newcommand{\Mp}{\operatorname{Mp}}

\newcommand{\tr}{\operatorname{tr}}
\newcommand{\Ad}{\operatorname{Ad}}
\newcommand{\Sch}{\mathcal S}

\newcommand{\K}{\mathsf K}
\newcommand{\Id}{\mathrm I}
\newcommand{\CK}{\mathcal C_{\K}}

\newtheorem{theorem}{Theorem}[section]
\newtheorem{proposition}[theorem]{Proposition}
\newtheorem{lemma}[theorem]{Lemma}
\newtheorem{corollary}[theorem]{Corollary}
\theoremstyle{definition}
\newtheorem{definition}[theorem]{Definition}
\theoremstyle{remark}

\title{Plane waves from commuting observables}
\author{Jonathan Holland}
\author{George Sparling}
\date{31 December 2026}
\begin{document}
\begin{abstract}
  Given a single Hilbert space carrying the twistor commutation relations, we represent the points of four-dimensional plane wave spacetimes by maximal abelian von Neumann algebras. The candidate point algebras form a ten-dimensional orbit of the Jacobi group. We impose, on these candidate point algebras, a first-order compatibility condition on their normalizers and prove that the locally maximal regular integral manifolds are conformal plane waves. Conversely, every Rosen plane wave embeds in this orbit. Transport of the joint generalized eigenstates of the commuting observables gives a master equation for fields of all helicities. Away from zero frequency in the parallel null direction, we recover the scalar wave, Weyl neutrino, and source-free Maxwell equations. For higher spins the field equation has a source term involving the Weyl curvature contraction that occurs in the Buchdahl compatibility condition.
\end{abstract}

\maketitle

\section{Introduction}

In \cite{HSTwistorHeisenberg}, we showed how to construct massless fields from the Heisenberg group of an eight-dimensional symplectic vector space equipped with a compatible complex structure $K$ of Hermitian signature $(2,2)$. The points of compactified Minkowski space are identified with the $K$-stable points of the Lagrangian Grassmannian via the usual Pl\"ucker embedding. The construction of points can be reformulated in operator-theoretic terms as follows. Let $\mathcal H$ carry an irreducible unitary representation of the real Heisenberg group associated with this symplectic space, with fixed nontrivial central character. Then each point $P$ of compactified Minkowski space determines a subalgebra of $\mathcal B(\mathcal H)$ given by the double commutant of the group of right translations belonging to $P$. This is a maximal abelian von Neumann algebra. Conversely, every $K$-stable maximal abelian von Neumann algebra generated by a real linear space of Heisenberg translations is of this form.

The spinors at a point are the common eigenvalues, and a Fourier basis for the helicity-generating fields at a point is given by the common generalized eigenstates. Tensoring with the appropriate half-density bundle fixes the normalization. A choice of unitary transport from a seed point fixes the phases and gives the helicity-generating fields at every other point.

In an affine chart and Schr\"odinger representation, the associated Fourier generator is
\begin{equation}\label{eq:flat-mode}
 \langle x,\lambda|k\rangle =
 \exp\left[i\left(x^{AA'}\bar k_Ak_{A'}
       +\bar\lambda^A\bar k_A+\lambda^{A'}k_{A'}\right)\right]
\end{equation}
evaluated against a basic Fourier mode $|k\rangle$. The associated fields satisfy the master equation
\begin{equation}\label{eq:flat-master}
 \nabla_{AA'}\psi+i\bar\partial_A\partial_{A'}\psi=0.
\end{equation}
Here $\partial_{A'}$ and $\bar\partial_A$ denote differentiation with respect to $\lambda^{A'}$ and $\bar\lambda^A$, respectively. Treating the two spinors as independent formal variables, we obtain \eqref{eq:flat-master} from the unfolded equation in~\cite[equation~(2.1)]{Vasiliev} by putting $b^A=\bar\lambda^A$ and $\bar b^{A'}=-i\lambda^{A'}$. Individual helicities are recovered from the pure spinor derivatives of $\psi$ at $\lambda=0$. For each isolated helicity the master equation implies the zero rest-mass field equation. The important point is that if $f\in\HH$, then $\psi_f(x,\lambda)=\langle x,\lambda|f\rangle$ is a generating function for zero rest-mass fields, understood distributionally for general Hilbert space data.

The purpose of this paper is to generalize this construction to plane waves. The first object to generalize is the idea of a point. A ``flat point'' is a maximal abelian self-adjoint algebra (MASA), which is $K$-stable and generated linearly by Heisenberg translations. A potential point is thus \emph{any} MASA inside $\mathcal B(\mathcal H)$. We restrict ourselves to the class of subalgebras of the form $U\mathcal A_0U^{-1}$, where $U$ belongs to a certain group of unitary operators and $\mathcal A_0$ is a fixed flat point (a {\em seed point}). Next, we characterize which collections of points represent plane wave spacetimes, and show that every plane wave is embedded as a collection of points on any maximal regular Rosen chart. Having the points, we consider the joint eigenstates of a seed point, together with a rule for propagating the joint eigenstates unitarily to the other points of the plane wave. Finally, we derive the master equation for a plane wave. For spin greater than one the contraction occurring in the Buchdahl obstruction shows up in the source term of the divergence equation. We shall also see how a change of parameter along the central null geodesic affects the fields. The phase required for conformal equivariance comes from the derived algebra of the quadratic normalizer.

Plane wave spacetimes are spacetimes that admit a complete dilation group whose fixed point set is a smooth curve, necessarily a null geodesic~\cite[Definitions~2--3 and Lemma~1]{HSPW1}. Here completeness means that every point has a limit under the dilation as $t\to-\infty$. The unstable manifolds of the dilation are the wavefronts, a family of null 3-planes that foliate the spacetime. An affine parameter $u$ along the fixed null geodesic can be extended to a coordinate labelling the wavefronts. The covector $d u$ is normal to the foliation and is covariantly constant. A plane wave can always be put locally into the Rosen form~\cite[Lemma~9]{HSPW1}
\[2\, d u\, d v- d y^Th(u)\, d y\]
where $y\in\mathbb R^2$ and $h(u)$ is symmetric and positive definite. In these coordinates, $\partial_v$ is the parallel null vector normal to the foliation, and the generator of a dilation fixing the $v=0$, $y=0$ null line is $2v\,\partial_v+y^i\partial_{y^i}$.

The isometry group of a plane wave contains a Heisenberg group of symmetries that preserves the foliation. This Heisenberg group acts transitively on the null geodesics transverse to the foliation~\cite[Section~6]{HSPW1}. Thus the orbit of a particular dilation includes the dilations that fix the other transverse null geodesics. It is convenient for local calculations to pick out a single dilation, and then restore covariance by applying the Heisenberg group. The Heisenberg group of symmetries is the five-dimensional Heisenberg group for {\em two} degrees of freedom, unlike the nine-dimensional Heisenberg group for four degrees of freedom belonging to the twistor space. We therefore call it the {\em little Heisenberg group}. The fixed null geodesic is called the {\em central null geodesic}.

The construction in this paper considers a fixed one-parameter group on twistor space that encodes the dilation structure of all plane waves simultaneously. We use coordinates $(z^1,z^2,z^3,z^4)$ so that the pseudo-Hermitian twistor form is the matrix
\[\eta=\begin{bmatrix}0&0&0&1\\0&0&1&0\\0&1&0&0\\1&0&0&0\end{bmatrix}.\]
The dilation is the one-parameter group
\[g_t = \operatorname{diag}(e^{-t},1,1,e^t).\]
The basis vector $e_4$ spans the expanding eigenspace of $g_t$. The null geodesic associated with this twistor will be identified with the central null geodesic. The contracting eigenspace spanned by $e_1$ is identified with a null geodesic ``at infinity''. This geodesic at infinity has a concrete geometric role in flat space. The wavefronts are the affine parts of the null cones of successive points on that geodesic. In Appendix~\ref{sec:null-geodesic-at-infinity} we characterize the null geodesic at infinity of a plane wave by local twistor transport when the Weyl curvature is nonzero somewhere.

An important feature of the construction is that {\em the same} dilation on twistor space belongs to {\em every} plane wave. Likewise, we realize the little Heisenberg group once and for all using quadratic twistor operators that are suitably compatible with the dilation. From the perspective of the twistor structure, all plane waves thus share the same background twistor space, the same dilation and little Heisenberg group, and the same representation $\mathcal H$ of the big Heisenberg group from which fields are constructed. The differences between plane waves are encoded by the dynamics, which select the MASAs within $\mathcal B(\mathcal H)$ to represent points.

One can associate to a point algebra its normalizer in the little Heisenberg group, which projects onto a Lagrangian two-plane in the quotient by the centre. The normalizer in the Jacobi group has additional structure. This additional structure allows us to encode a contact condition on families of MASAs. Its maximal regular integral manifolds, with their natural incidence structure, are locally precisely the conformal Rosen plane waves.

Once the points are specified, we turn to the basic eigenstates. We specify these at an initial seed point algebra, and then use the normalized unitary evolution to transport them to every other point algebra of the plane wave. The main result concerning fields is that, if $f\in\mathcal H$, then the helicity-generating field $\psi_f(x,\lambda)=\langle x,\lambda|f\rangle$ satisfies the master equation
\begin{equation}\label{eq:master}
 \nabla_{AA'}\psi_f+i\partial_{A'}\bar\partial_A\psi_f
   =\tfrac12\ell_{AA'}\partial_v^{-1}\CK\psi_f,
\end{equation}
where $\ell_{AA'}=\bar o_Ao_{A'}$ is the one-form $d u$, $o_{A'}$ is a covariantly constant spinor, $\partial_v^{-1}$ is spectral inversion away from the zero Fourier mode of $v$, and $\CK$ is an operator involving the curvature that inserts $o_{A'}$ and $\bar o_A$ into the generating function. For general Hilbert space data the equation is understood weakly away from zero $v$-frequency. In Section~\ref{sec:master} we use the spinor $s^{A'}=2\lambda^{A'}$. This accounts for the factor $4$ in the mixed derivative in \eqref{eq:field-master}.

\section{The flat space model}\label{sec:flat}

Let $\mathbb T=\mathbb C^4$ be the non-projective twistor space. We work in a fixed basis $(e_1,e_2,e_3,e_4)$ of $\mathbb T$, such that the pseudo-Hermitian form is
\[\eta_{\alpha\beta}=\langle e_\alpha,e_\beta\rangle
 =\begin{bmatrix}0&0&0&1\\0&0&1&0\\0&1&0&0\\1&0&0&0\end{bmatrix}.\]
For $z,w\in\mathbb T$, we thus have
\[\langle z,w\rangle = z^\dagger\eta w.\]

Let $\mathcal H$ be a Hilbert space carrying an irreducible unitary representation of the real Heisenberg group associated with $\mathbb T$. We introduce the operator-valued twistor $Z^\alpha$, whose components are unbounded operators on a common invariant dense domain in $\mathcal H$, and impose the twistor conjugation relation
\[\bar Z_\alpha = \sum_{\beta=1}^4
\eta_{\alpha\beta}(Z^\beta)^\dagger.\]
Here the dagger means the Hermitian adjoint in the Hilbert space $\mathcal H$. The canonical twistor commutation relations are
\[
[Z^\alpha,Z^\beta]=[\bar Z_\alpha,\bar Z_\beta]=0,\qquad
[Z^\alpha,\bar Z_\beta]=\hbar\delta^\alpha_\beta I.
\]
We take $\hbar>0$. By the algebra generated by strongly commuting observables we shall always mean the von Neumann algebra generated by their spectral projections, or equivalently by the corresponding Weyl unitaries.

\begin{proposition}\label{prop:weyl}
The correspondence $P\mapsto\A(P)$ between real Lagrangian four-planes and maximal abelian algebras generated by real linear spaces of Weyl translations is one-to-one. The $K$-stable algebras correspond to the totally null complex two-planes in $\mathbb T$, the points of compactified Minkowski space.
\end{proposition}
\begin{proof}
Put $\Omega=\Im\langle\, ,\,\rangle$ and $Kz=iz$. Then $\Omega(z,Kw)=\Re\langle z,w\rangle$. Thus a $K$-invariant real Lagrangian is a totally null complex two-plane, and conversely.

Write $B_z=z^\alpha\bar Z_\alpha$ and $W(z)=\exp[-i(B_z+B_z^\dagger)/\sqrt2]$. For any real subspace $P$ of $\mathbb T$, put
\[\A(P)=\{W(w):w\in P\}''.\]
By the Weyl relations
\[W(z)W(tw)=e^{-it\hbar\Omega(z,w)}W(tw)W(z).\]
Since $t$ is arbitrary, $W(z)\in\A(P)'$ just when $z\in P^{\perp_\Omega}$. In particular $\A(P^{\perp_\Omega})\subseteq\A(P)'$. Taking commutants gives
\[P\subseteq\{z:W(z)\in\A(P)\}\subseteq\{z:W(z)\in\A(P^{\perp_\Omega})'\}
       =(P^{\perp_\Omega})^{\perp_\Omega}=P .\]

In particular $\A(P)=\A(P)'$ implies $P=P^{\perp_\Omega}$. Conversely, in the Schr\"odinger representation belonging to a Lagrangian splitting $\mathbb T_{\R}=P\oplus P^*$, the translations of $P$ act on $L^2(P^*)$ by the characters of $P^*$. These generate the full multiplication algebra, which is maximal abelian. Finally $K$ acts by $\A(P)\mapsto\A(KP)$ and we have just proved injectivity.
\end{proof}

A two-twistor is an element of $\wedge^2\mathbb T$, i.e., a $4\times 4$ complex matrix $X^{\alpha\beta}$ such that $X^{\beta\alpha}=-X^{\alpha\beta}$. Define the conjugation by
\[\bar X_{\alpha\beta} = \overline{X^{\gamma\delta}}\eta_{\alpha\gamma}\eta_{\beta\delta}.\]

For $0\ne X\in\Lambda^2\mathbb T$, put
\begin{equation}\label{eq:klein-observables}
 A_X^\alpha=X^{\alpha\beta}\bar Z_\beta,\qquad
 \bar A_{X\alpha}=\bar X_{\alpha\beta}Z^\beta.
\end{equation}

\begin{lemma}\label{lem:commutator}
We have $\bar A_{X\gamma}=\eta_{\gamma\alpha}(A_X^\alpha)^\dagger$. The components within either family commute. The mixed commutator is
\begin{equation}\label{eq:klein-commutator}
 [A_X^\alpha,\bar A_{X\gamma}]
       =\hbar X^{\alpha\beta}\bar X_{\beta\gamma}\Id.
\end{equation}
\end{lemma}
\begin{proof}
The first identity follows from the twistor conjugation relation. Each of the unmixed commutators vanishes by linearity, and
\[[A_X^\alpha,\bar A_{X\gamma}]
 =X^{\alpha\beta}\bar X_{\gamma\delta}[\bar Z_\beta,Z^\delta]
 =-\hbar X^{\alpha\beta}\bar X_{\gamma\beta}\Id
 =\hbar X^{\alpha\beta}\bar X_{\beta\gamma}\Id .\qedhere\]
\end{proof}

\begin{proposition}\label{prop:klein}
For nonzero $X$, the operators \eqref{eq:klein-observables} commute if and only if $[X]$ is a Lorentzian-real point of the Klein quadric. In this case their four independent real components strongly commute and generate a maximal abelian spectral algebra $\A_X$. The joint spectrum of the $A_X^\alpha$ is the complex two-plane
\begin{equation}\label{eq:klein-spectrum}
 S_X=\operatorname{im}(X:\mathbb T^*\longrightarrow\mathbb T)
     =\{\lambda\in\mathbb T:\lambda\wedge X=0\}.
\end{equation}
\end{proposition}
\begin{proof}
Commutation is equivalent to $X^{\alpha\beta}\bar X_{\beta\gamma}=0$. A nonzero skew matrix in dimension four has rank two or four. Rank four is impossible here, so $X$ has rank two and is decomposable, say $X=a\wedge b$, or equivalently $X\wedge X=0$. This is the Klein equation.

Now $\ker X$ is the annihilator of $S_X=\operatorname{span}(a,b)$, and $\operatorname{im}\bar X$ is spanned by the Hermitian duals of $a,b$. Thus $X\bar X=0$ if and only if $S_X$ is totally null, i.e., $[X]$ is a point of real compactified Minkowski space. Also $\lambda\wedge a\wedge b=0$ precisely for $\lambda\in S_X$.

The plane $S_X$, being totally null, is a Lagrangian four-plane in the underlying real symplectic space. By the Stone--von Neumann theorem~\cite[Chapter~1]{Folland}, we can therefore choose a Schr\"odinger representation in which $a^\alpha\bar Z_\alpha$ and $b^\alpha\bar Z_\alpha$ are just multiplication by the two complex coordinates $z,w$ on $L^2(\mathbb C^2)$. In this representation $A_X^\alpha$ is multiplication by
\[\lambda^\alpha = wa^\alpha-zb^\alpha.\]
Thus $\lambda$ ranges over the whole of $S_X$, with multiplicity one, and $\A_X=\A(S_X)$ is the maximal abelian algebra of all bounded multiplication operators. The simultaneous eigenstates in this representation are just the Dirac delta functions.
\end{proof}

In the order $(1,2\,;\,4,3)$ of the twistor coordinates write a twistor as $(\omega,\pi)$. The totally null planes transverse to the plane at infinity $\pi=0$ are the graphs
\[P_x=\{(-ix\pi,\pi):\pi\in\C^2\},\qquad
 x=x^\dagger=\begin{pmatrix}v&\bar z\\z&u\end{pmatrix},
 \qquad z=(y^1+iy^2)/\sqrt2 .
\]
Indeed, total nullity says precisely that the graph matrix is skew Hermitian.

We recall Penrose's description of null geodesics~\cite{PenroseTwistor} in these coordinates.

\begin{proposition}\label{prop:flat-incidence}
Two distinct points $[X],[Y]$ of real compactified Minkowski space are null related if and only if $S_X\cap S_Y\ne0$, or equivalently
\begin{equation}\label{eq:klein-incidence}
 X\wedge Y=0.
\end{equation}
The planes through a fixed null twistor form a null geodesic.
\end{proposition}
\begin{proof}
The four vectors in a pair of bases for $S_X$ and $S_Y$ have exterior product proportional to $X\wedge Y$. Thus \eqref{eq:klein-incidence} says that the planes meet in a line $L$.

Fix a null line $L$. The totally null planes through $L$ correspond to the null lines of $L^\perp/L$. These form a circle since the quotient has signature $(1,1)$. In an affine chart meeting the circle at $P_{x_0}$ write $L=\C(-ix_0\pi,\pi)$. Then
\[L\subset P_x\quad\Longleftrightarrow\quad (x-x_0)\pi=0 .\]
In a unitary basis with first vector proportional to $\pi$, only the bottom right entry of the Hermitian matrix $x-x_0$ is free. We therefore have a straight line of null direction. Conversely a nonzero null direction is a singular Hermitian matrix, and its kernel gives back $\C\pi$.
\end{proof}

The pseudo-Hermitian form on two-twistors is given by the mixed commutator. Indeed, putting $(X,Y)=\tfrac12\bar X_{\alpha\beta}Y^{\alpha\beta}$, the calculation of \eqref{eq:klein-commutator} gives
\[[A_X^\alpha,\bar A_{Y\alpha}]=-2\hbar(Y,X)\Id.\]
At real points $(X,dX)=0$, so $(dX,dX)$ defines a conformal metric. Choosing a real point $[I]$ as infinity twistor gives the flat representative
\[g_I=\frac{(dX,dX)}{|(I,X)|^2}\]
on the complement of its null cone $(I,X)=0$. Indeed, for $I_\infty=e_1\wedge e_2$, taking $X$ to be the exterior product of the two graph columns in order, we have
\[(I_\infty,X)=1,\qquad
 (dX,dX)=2\det(dx)=2\,du\,dv-dy^Tdy.\]

\subsection{The seed point}

We take as seed the origin of the affine chart,
\[P_0=\Span_{\C}(e_3,e_4),\qquad X_0=e_3\wedge e_4,\qquad \A_0=\A_{X_0}.\]
We shall realize $\A_0$ as the momentum algebra. This makes its spectral transform an ordinary Fourier transform.

From now on we set $\hbar=1$. In the Schr\"odinger representation on $L^2(\C^2)$ put $q=(\alpha,\beta)^T$. We use the spin frame of Section~\ref{sec:master} throughout. Thus the graph matrix $x$ has row index $A'$ and column index $A$, and $q$ has components $\bar k_A$. In particular
\[
  (x^{AA'})_{A,A'}=x^T,\qquad
  (k_{0'},k_{1'})^T=\bar q,\qquad
  x^{AA'}\bar k_A k_{A'}=q^\dagger xq .
\]
The twistor operators are
\[(Z^1,Z^2,Z^4,Z^3)=(\partial_{\bar\alpha},\partial_{\bar\beta},
                    \alpha,\beta).\]
Here and below the complex derivatives are Wirtinger derivatives. The adjoints of $\partial_{\bar\alpha},\partial_{\bar\beta}$ are $-\partial_\alpha,-\partial_\beta$, so these operators satisfy the twistor commutation relations on $\Sch(\C^2)$.

\begin{lemma}\label{lem:seed}
The algebra $\A_0$ is generated by $Z^1,Z^2$ and their adjoints $\bar Z_4,\bar Z_3$. It is the algebra generated by the real translations in $(\alpha,\beta)$.
\end{lemma}
\begin{proof}
For $X_0=e_3\wedge e_4$ the two columns in \eqref{eq:klein-observables}, in the original order $(1,2,3,4)$, are
\[A_{X_0}=(0,0,\bar Z_4,-\bar Z_3)^T,\qquad
 \bar A_{X_0}=(-Z^2,Z^1,0,0)^T.
\]
Since $\bar Z_4=(Z^1)^\dagger$ and $\bar Z_3=(Z^2)^\dagger$, these generate the joint momentum algebra. The real and imaginary parts of the two complex momenta generate the four real translations.
\end{proof}

We take the Fourier transform at the seed to be
\begin{equation}\label{eq:seed-fourier}
 (\mathscr F_+f)(\lambda)=\pi^{-2}\int_{\C^2}
 e^{i(\bar\lambda^A\bar k_A+\lambda^{A'}k_{A'})}f(q)\, d^4q .
\end{equation}
With real Lebesgue measure the factor $\pi^{-2}$ makes this transform unitary, since the real Fourier pairing has a factor two in each of the four coordinates.

\begin{proposition}\label{prop:flat-field}
The simultaneous spectral transform at $P_x$ has Fourier kernel \eqref{eq:flat-mode} with measure $\pi^{-2} d^4q$. It satisfies \eqref{eq:flat-master}. Its pure spinor derivatives at the fibre origin give the zero rest-mass fields of the respective helicities.
\end{proposition}
\begin{proof}
Put $j_x=\binom{-ix}{I}$ and $X=j_x\epsilon j_x^T$, where $\epsilon$ is an invertible alternating matrix. Direct substitution gives
\[
 A_X=j_x\epsilon(-\partial_q-ix^T\bar q)
     =e^{-iS_x}j_x\epsilon(-\partial_q)e^{iS_x},
 \qquad S_x=q^\dagger xq .
\]
Thus the transform at $P_x$ is $\mathscr F_+e^{iS_x}$. Indeed, integrating by parts in \eqref{eq:seed-fourier} replaces $i\partial_q$ by $\bar\lambda$ and $i\partial_{\bar q}$ by $\lambda$, so the eigenvalue column of $A_X$ is $i j_x\epsilon\bar\lambda$.

For the kernel $F$ of \eqref{eq:flat-mode} we have
\[\bar\partial_A\partial_{A'}F=-\bar k_A k_{A'}F=i\nabla_{AA'}F .\]
This proves \eqref{eq:flat-master}. Contracting with a spinor derivative we get
\[\nabla^{AA'}\partial_{A'}\psi_f
   =-i\bar\partial^A\partial^{A'}\partial_{A'}\psi_f=0 ,
\]
by antisymmetry of the spin metric. Similarly $\nabla^{AA'}\bar\partial_A\psi_f=0$. Hence the divergence of \eqref{eq:flat-master} gives the wave equation for $\psi_f$ itself. Further primed derivatives of the first identity, or unprimed derivatives of the second, give the zero rest-mass equations on setting $\lambda=0$.

For $f\in\HH$ we make this restriction in the sense of distributions in $x$. It suffices to integrate by parts in the one direction $T=\partial_u+\partial_v$, since $T S_x=|\alpha|^2+|\beta|^2$. Indeed, on pairing with $\varphi\in C_c^\infty$ in $x$, the datum in \eqref{eq:seed-fourier} becomes $f(q)b_\varphi(q)$, where
\[b_\varphi(q)=\int e^{iS_x}\varphi(x)\,d^4x
  =\frac{1}{(1+|q|^2)^N}\int e^{iS_x}(1+iT)^N\varphi(x)\,d^4x .
\]
For $j$ spinor derivatives take $2N>j+2$. Then $|q|^j b_\varphi\in L^2(\C^2)$, so by Cauchy--Schwarz we can differentiate under the integral sign and set $\lambda=0$.

For a constant spinor $\mu$ put $\delta=\mu^{A'}\partial_{A'}$. Repeated use of \eqref{eq:flat-master} gives, for $m,r\ge0$,
\[\left.\bar\delta^m\delta^{m+r}\psi_f\right|_{\lambda=0}
  =(i\bar\mu^A\mu^{A'}\nabla_{AA'})^m
    \left.\delta^r\psi_f\right|_{\lambda=0}.
\]
In the integral for the pure derivative on the right, the factor $(i\mu^{A'}k_{A'})^r$ has weight $-r$ under $q\mapsto e^{i\theta}q$, since $k=\bar q$. Both $S_x$ and the measure have weight zero. Thus we get just the contribution of weight $r$ in $f$, or helicity $r/2$ since the rotation angle is $2\theta$. Interchanging primed and unprimed indices gives helicity $-r/2$.
\end{proof}

\subsection{The twistor dilation}

On twistor space, we consider the dilation $g_t=\operatorname{diag}(e^{-t},1,1,e^t)$. The expanding eigenspace of $g_t$ determines the central null geodesic of a plane wave, while the contracting eigenspace determines the null geodesic at infinity. Let $\hat d$ be the associated self-adjoint generator on $\HH$, so that
\[D_t=e^{-it\hat d},\qquad D_tZD_t^{-1}=g_tZ .\]
We say that $P$ has weight $r$ under the dilation if $D_tPD_t^{-1}=e^{rt}P$.

\begin{lemma}\label{lem:dil}
In the seed representation we may take
\[(D_tf)(\alpha,\beta)=e^tf(e^t\alpha,\beta),\qquad
 \hat d=i(1+\alpha\partial_\alpha+\bar\alpha\partial_{\bar\alpha}).
\]
On our common invariant domain the weight $r$ condition is $[\hat d,P]=irP$.
\end{lemma}
\begin{proof}
In the two real coordinates $x$ of $\alpha$, with $P_x=-i\partial_x$, the generator is the symmetrized product
\[\hat d=-\tfrac12(x^TP_x+P_x^Tx)=i(1+x^T\partial_x).\]
Indeed $\partial_tD_tf=-i\hat d D_tf$ on $\Sch(\C^2)$. In the integral for $\|D_tf\|^2$ the factor $e^{2t}$ is just the Jacobian of $\alpha\mapsto e^t\alpha$, giving unitarity. The same substitution in \eqref{eq:seed-fourier} gives
\[(\mathscr F_+D_tf)(\lambda^{0'},\lambda^{1'})
   =e^{-t}(\mathscr F_+f)(e^{-t}\lambda^{0'},\lambda^{1'}).
\]
Now $Z^4$ is multiplication by $\alpha$, and $iZ^1$ is multiplication by $\lambda^{0'}$ after Fourier transformation. Their weights are therefore $1$ and $-1$ respectively. The second coordinate is fixed in both representations.

For $P(t)=D_tPD_{-t}$ we have $iP'(t)=D_t[\hat d,P]D_{-t}$. Hence the commutator condition is equivalent to $P'(t)=rP(t)$, with $P(0)=P$.
\end{proof}

\begin{proposition}\label{prop:fixed-rays}
To each wavefront $u=s$ there correspond two fixed points of the dilation
$(u,v,y)\mapsto(u,e^{2t}v,e^ty)$, namely
\[
 P(s)=\Span_{\C}(e_4,e_3-is e_2),\qquad
 I_s=\Span_{\C}(e_1,e_3-is e_2).
\]
The null cone at $I_s$ and contraction to $P(s)$ pick out the same wavefront,
\[
 P_x\cap I_s\ne\{0\}\quad\Longleftrightarrow\quad u=s
 \quad\Longleftrightarrow\quad\lim_{t\to-\infty}g_t^{-1}P_x=P(s).
\]
The two pencils $P(s)$ and $I_s$, completed at $s=\infty$ by replacing $e_3-is e_2$ by $e_2$, exhaust the fixed points. They are the central null geodesic through the seed and the null geodesic at infinity, respectively.
\end{proposition}
\begin{proof}
Recall that the coefficient $z$ in $B_z=z^\alpha\bar Z_\alpha$ transforms by the inverse dilation, since $D_t\bar ZD_t^{-1}=g_t^{-T}\bar Z$. Thus
\[D_tW(z)D_t^{-1}=W(g_t^{-1}z),\qquad
 D_t\A_XD_t^{-1}=\A_{g_t^{-1}Xg_t^{-T}} .
\]
On the graph $P_x$ this replaces $x$ by $d_t x d_t$, where $d_t=\operatorname{diag}(e^t,1)$, giving the affine formula.

For $t\ne0$ an invariant plane splits under the three spectral projections of $g_t$. A totally null two-plane cannot lie in the middle eigenspace, of signature $(1,1)$, or contain both $e_1$ and $e_4$, since they pair to one. Hence it contains just one of these twistors. The second summand can be any null line in the middle space, i.e., $\ell_s=\C(e_3-is e_2)$ for $s\in\R$, or $\C e_2$. This gives the two pencils of Proposition~\ref{prop:flat-incidence}.

Now the columns spanning $P_x$ are
\[e_4-i(ve_1+ze_2),\qquad e_3-i(\bar z e_1+ue_2).\]
The first reduces to $e_4$ along the central geodesic $v=y=0$. For incidence with $I_s$ only the second column can enter, there being no $e_4$ component in $I_s$. Modulo $e_1$ this column spans $\ell_u$, so incidence says $u=s$.
\end{proof}

Taking $J_s=e_1\wedge(e_3-is e_2)$ as the Pl\"ucker representative of $I_s$, we have $(J_s,X)=i(s-u)$. Thus choosing $J_s$ as infinity twistor gives
\[g_{J_s}=\frac{g_{I_\infty}}{(u-s)^2},
 \qquad T=-\frac1{u-s}\]
with $T$ the new affine wavefront parameter. This is the flat case of Corollary~\ref{cor:ngi-vacuum}.

\subsection{The little Heisenberg group}

We consider quadratics invariant under the common twistor phase $Z\mapsto e^{i\theta}Z$. The dilation singles out a self-adjoint quadratic operator of weight two, up to a constant factor,
\[C=(Z^4)^\dagger Z^4=\bar Z_1Z^4 .\]
Note that the factors commute, by the canonical twistor commutation relation. We have
\[D_tCD_t^{-1}=e^{2t}C,\qquad [\hat d,C]=2iC .\]
The operators introduced thus far have the following weights
\[ \begin{array}{c|ccccc}
    P&Z^1&Z^2&Z^3&Z^4&C\\ \hline
    r&-1&0&0&1&2
  \end{array}.
\]

Next, define weight-one self-adjoint operators $Q_1,Q_2,Y_1,Y_2$ by
\begin{align*}
 Q_1+iQ_2&=\sqrt2\,\bar Z_1Z^3,\\
 Y_1+iY_2&=-i\sqrt2\,\bar Z_1Z^2 .
\end{align*}
Write $Q=(Q_1,Q_2)^T$, $Y=(Y_1,Y_2)^T$ and put
\[V=\operatorname{span}_{\R}\{Q_1,Q_2,Y_1,Y_2\},\qquad
 \mathfrak n=V\oplus\R C .\]
We use the real Lie bracket $\{X,Y\}=i^{-1}[X,Y]$ on self-adjoint generators. Write
\[W_{a,s,c}=\exp[-i(a^TQ+s^TY+cC)],\qquad a,s\in\R^2,\quad c\in\R.\]
In the Schr\"odinger representation put $p=|\alpha|^2$, $x=(\Re\alpha,\Im\alpha)^T$, $b=(\Re\beta,\Im\beta)^T$ and $P_b=-i\partial_b$. We shall use
\[R_\alpha=\begin{pmatrix}x_1&x_2\\-x_2&x_1\end{pmatrix},
 \qquad O_\alpha=R_\alpha/\sqrt p,\qquad \xi=\sqrt2 O_\alpha b
 \quad(\alpha\ne0).
\]

\begin{proposition}\label{prop:little-heis}
The part of positive weight in the Lie algebra of phase-invariant self-adjoint quadratics is the five-dimensional Heisenberg algebra $\mathfrak n=V\oplus\R C$, graded by the weights one and two. Its action on $\HH$ integrates to a faithful unitary representation of the little Heisenberg group $G$.
\end{proposition}
\begin{proof}
Up to adjoints the table leaves just three monomials of phase zero and positive weight,
\[(Z^4)^\dagger Z^2,\qquad (Z^4)^\dagger Z^3,\qquad (Z^4)^\dagger Z^4 .\]
The first two give two real generators apiece. The last is already self-adjoint.

In the Schr\"odinger representation we have
\[C=p,\qquad Q=\sqrt2 R_\alpha b,\qquad Y=\tfrac1{\sqrt2}R_\alpha P_b .\]
Here $\alpha$ is a parameter. On the fibre at $\alpha\ne0$ these last two equations take the particularly simple form
\[(Q,Y)=\sqrt p\,(\xi,-i\partial_\xi),\]
since $R_\alpha/\sqrt p$ is orthogonal. Thus $C$ commutes strongly with $Q,Y$ and
\[[Q_i,Y_j]=i\delta_{ij}C,\qquad [Q_i,Q_j]=[Y_i,Y_j]=0.\]
The exponential can be written symmetrically as
\[W_{a,s,c}=e^{-icC}e^{-ia^TQ/2}e^{-is^TY}e^{-ia^TQ/2}.\]
Indeed, scaling $(a,s,c)$ by $t$ on the right gives a one-parameter group with the required derivative at zero. The two half phases are evaluated at $\xi$ and $\xi-\sqrt p\,s$. Their sum is the full phase at the midpoint. Thus
\[(W_{a,s,c}g)(\xi)=e^{-ipc-i\sqrt p\,a^T(\xi-\sqrt p\,s/2)}
                  g(\xi-\sqrt p\,s)\]
and, on composing, the group law
\[(a,s,c)(a',s',c')=(a+a',s+s',c+c'+\tfrac12(a^Ts'-s^Ta')) .\]

It suffices to check faithfulness on the centre. Indeed the commutator of any noncentral element with a suitable second element is nontrivial and central. But $e^{-ic|\alpha|^2}=1$ for almost all $\alpha$ implies $c=0$.
\end{proof}

We give $V$ the symplectic form $\Omega_0$ defined by $\{v,w\}=\Omega_0(v,w)C$.

\subsection{The little metaplectic group}

We want the same metaplectic transformation on all the $\xi$-fibres. In terms of the row $\zeta=(Q_1,Q_2,Y_1,Y_2)$ the canonical variables on such a fibre are $p^{-1/2}\zeta$. Thus for a real symmetric $4\times 4$ matrix $M$ we put
\[\mathcal Q(M)=\frac1{2C}\,\zeta M\zeta^T
   =\frac1{4C}\sum_{\mu,\nu}M_{\mu\nu}
        (\zeta_\mu\zeta_\nu+\zeta_\nu\zeta_\mu).
\]
There is no zero eigenspace of $C$, since $\alpha=0$ has measure zero. Its spectral inverse is multiplication by $1/p$ on $\{f\in\HH:f/p\in L^2\}$. We shall do the calculations on the common invariant dense domain
\[\mathscr D=C_c^\infty(\C\setminus\{0\};\Sch(\C)),\]
with compact support away from zero in $\alpha$ and Schwartz dependence on $\beta$.

\begin{proposition}\label{prop:mp}
The $\mathcal Q(M)$ form a Lie algebra $\mathfrak q$ acting on $V$ as $\mathfrak{sp}(4,\R)$. The corresponding little metaplectic group $\Mp(4,\R)$ commutes with the dilation and, together with $G$, generates the Jacobi group $G\rtimes\Mp(4,\R)$.
\end{proposition}
\begin{proof}
In our ordering of the generators,
\[\Omega_0=\begin{pmatrix}0&I\\-I&0\end{pmatrix},\qquad
 \{\zeta_\mu,\zeta_\nu\}=C(\Omega_0)_{\mu\nu}.
\]
Consequently $\{\mathcal Q(M),\zeta\}=\zeta X$, where $X=M\Omega_0$. Applying this derivation to $\zeta N\zeta^T/(2C)$ gives, without interchanging any two operators,
\[\{\mathcal Q(M),\mathcal Q(N)\}
   =\mathcal Q(XN+NX^T),\qquad
 (XN+NX^T)\Omega_0=[X,N\Omega_0].
\]
Here one sees the reason for dividing by $C$. Otherwise the matrix acting on the generators would be $CX$. As $M=-X\Omega_0$ is symmetric precisely for $X\in\mathfrak{sp}(4,\R)$, this proves the Lie algebra assertion.

In the $\xi$ coordinates $\mathcal Q(M)$ is the Weyl ordered quadratic in $(\xi,-i\partial_\xi)$, independent of $\alpha$. We can therefore use the same metaplectic representation~\cite[Chapter~4]{Folland} on every fibre. It preserves $\mathscr D$ and commutes with $D_t$, since $O_{e^t\alpha}=O_\alpha$. In particular the quadratics have weight zero.

Exponentiating the first bracket gives
\[e^{-it\mathcal Q(M)}\zeta e^{it\mathcal Q(M)}=\zeta e^{tX}.\]
Thus the little metaplectic group normalizes $G$ and fixes its centre pointwise. On $\mathfrak n/\R C$ the metaplectic action has kernel $\{\pm\Id\}$, whereas $G$ acts trivially. This leaves only $-\Id$ as a possible nontrivial element of the intersection. It would have to belong to the centre of $G$, which is impossible since $e^{-ic|\alpha|^2}$ cannot be identically $-1$.
\end{proof}

\subsection{Candidate quadratic point algebras}

The candidate point algebras for a plane wave belong to the orbit $\mathcal O$ of the seed under the Jacobi group,
\[\OO=\{U\A_0U^{-1}:U\in G\rtimes\Mp(4,\R)\}.\]
Our strategy is first to study the points along the central null geodesic, and then orbit them under the little Heisenberg group $G$. The relevant orbit is the space of \emph{fixed algebras}
\[\FF=\{U\A_0U^{-1}:U\in\Mp(4,\R)\}.\]
These algebras are invariant under the dilation group $D_t$. We give both orbits their smooth homogeneous space structures.

\begin{lemma}\label{lem:retraction}
The stabilizer of the seed in the Jacobi group is the semidirect product of its Heisenberg and metaplectic stabilizers. The fixed point set of the dilation in $\OO$ is $\FF$, and
\[r(\A)=\lim_{t\to-\infty}D_t\A D_t^{-1}\]
is a smooth retraction of $\OO$ onto $\FF$ whose fibres are the $G$-orbits.
\end{lemma}
\begin{proof}
Every $G$-orbit in $\OO$ meets $\FF$. Suppose it meets it at $\mathcal B$ and $\mathcal B'=w\mathcal B w^{-1}$, where $w=W_{a,s,c}$. Both algebras are fixed by the dilation, so for every $t$ we have
\[\mathcal B'=w_t\mathcal B w_t^{-1},\qquad
 w_t=D_twD_t^{-1}=W_{e^ta,e^ts,e^{2t}c}.\]
Letting $t\to-\infty$ gives $\mathcal B'=\mathcal B$. Here the limit is in the homogeneous space $\OO$. The stabilizer is closed since $g\A_0g^{-1}=\A_0$ is equivalent, by maximal abelianness, to $[gAg^{-1},B]=0$ for every $A,B\in\A_0$, a strongly closed condition on the unitary $g$.

In particular if $wU$ fixes the seed, with $U\in\Mp(4,\R)$, then $U\A_0U^{-1}$ belongs to $\FF$ and is on the orbit of the seed under $G$. Hence $U$ fixes the seed, as does $w$. The projection $wU\mapsto U$ therefore induces a smooth map $\OO\to\FF$. For any $\mathcal B\in\FF$ we have
\[D_t(w\mathcal B w^{-1})D_t^{-1}=w_t\mathcal B w_t^{-1}\longrightarrow\mathcal B
 \quad(t\to-\infty).\]
Thus the induced map is $r$ and the fixed set is exactly $\FF$.
\end{proof}

\subsection{Stabilizer of a fixed algebra}

Let $\mathcal B\in\mathcal F$ be a fixed algebra. Consider its normalizer in $V$,
\[L(\mathcal B)=\{v\in V:e^{-itv}\mathcal B e^{itv}=\mathcal B
                     \text{ for all }t\}.
\]

\begin{proposition}\label{prop:heis-stab}
The full Heisenberg stabilizer of $\mathcal B$ is $G_{\mathcal B}=\exp(-iL(\mathcal B))$, where $L(\mathcal B)$ is a Lagrangian two-plane in $V$. At the seed,
\[L(\A_0)=\operatorname{span}_{\R}(Y_1,Y_2).\]
In a neighborhood of $L(\A_0)$ any Lagrangian plane is of the form
\[L_H=\operatorname{span}_{\R}\left\{
 Y_i+\sum_{j=1}^2H_{ij}Q_j:i=1,2\right\},\]
where $H$ is a symmetric $2\times2$ matrix.
\end{proposition}
\begin{proof}
We have already calculated the orbit of the seed under $G$. In fact it is just the wavefront $u=0$ in flat space. To see this, write
\[W_{a,s,c}=W_{a,0,v}W_{0,s,0},\qquad v=c-\tfrac12a^Ts .\]
The factor on the right makes the linear substitution
\[(x,b)\longmapsto (x,b-R_\alpha^Ts/\sqrt2)\]
of determinant one, so conjugates translations into translations. The factor on the left multiplies by
\[\exp\bigl[-i(v|\alpha|^2+\sqrt2\,a^TR_\alpha b)\bigr]
       =\exp(-iq^\dagger x_{v,a}q),\qquad
 x_{v,a}=\begin{pmatrix}v&\bar z\\z&0\end{pmatrix},\quad
 z=(a_1+ia_2)/\sqrt2 .
\]
By Proposition~\ref{prop:flat-field} the resulting point is $P_{x_{v,a}}$. It is the origin if and only if $a=0$ and $v=0$, leaving precisely the subgroup $W_{0,s,0}$.

Thus $L(\A_0)$ is the $Y$-plane, which is Lagrangian. For $\mathcal B=U\A_0U^{-1}$ both the subgroup and its Lie algebra are carried over by $\Ad_U$, symplectic on $V$. In the graph chart transverse to the $Q$-plane we have
\[\{(Y+HQ)_i,(Y+HQ)_j\}=(H_{ij}-H_{ji})C,\]
giving the asserted parametrization.
\end{proof}

We look at the quadratic normalizer of $\mathcal B\in\FF$,
\[\mathfrak h_{\mathcal B}=\{F\in\mathfrak q:
 e^{-itF}\mathcal B e^{itF}=\mathcal B \text{ for all }t\}.\]

\begin{proposition}\label{prop:seed-normalizer}
At the seed $\A_0$,
\[\mathfrak h_0:=\mathfrak h_{\A_0}
   =\operatorname{span}_{\R}\{L_{\mathrm{scale}},L_{\mathrm{rot}},N_0\},\]
where
\[L_{\mathrm{scale}}=\frac{Q^TY+Y^TQ}{2C},\qquad
 L_{\mathrm{rot}}=\frac{Q_1Y_2-Q_2Y_1}{C},\qquad
 N_0=\frac{Y_1^2+Y_2^2}{2C}.
\]
\end{proposition}
\begin{proof}
Recall that $\A_0$ is generated by the translations in $x$ and $b$, with infinitesimal generators $P_x=-i\partial_x$ and $P_b=-i\partial_b$, respectively. In these coordinates we have
\[L_{\mathrm{scale}}=-i(1+b^T\partial_b),\qquad
 L_{\mathrm{rot}}=-i(b_1\partial_{b_2}-b_2\partial_{b_1}),\qquad
 N_0=-\tfrac14\Delta_b .
\]
The first two generate dilations and rotations of the $b$-plane. These conjugate translations to translations, and so preserve $\A_0$. Also $N_0=P_b^TP_b/4$, so $e^{itN_0}$ belongs to $\A_0$ itself. Thus all three operators belong to $\mathfrak h_0$.

Conversely, suppose that $U\in\Mp(4,\R)$ preserves $\A_0$. We first show that $U$ must commute with $P_x$. Put
\[\widetilde P_x=UP_xU^{-1}.\]
Since the spectral projections of both $P_x$ and $\widetilde P_x$ belong to $\A_0$, we have
\[[P_{x,j},\widetilde P_{x,k}]=0.\]
Now every element of the little metaplectic group commutes with the coordinates $x$ and with the dilation generator $\hat d$. Consequently
\[\hat d=iI-x^TP_x=iI-x^T\widetilde P_x.\]
Taking the commutator with $P_{x,j}$ gives
\[iP_{x,j}=[P_{x,j},\hat d]=i\widetilde P_{x,j}\]
as claimed.

Thus $U$ commutes with rotations of the $x$-plane, since it commutes with both $x$ and $P_x$. But it also commutes with simultaneous rotations of the $x$ and $b$ planes, since the little Heisenberg generators are invariant under the common twistor phase. Hence $U$ commutes with rotations of the $b$-plane alone.

Now $U$ must preserve the Heisenberg stabilizer of $\A_0$, so by Proposition~\ref{prop:heis-stab} we have
\[UYU^{-1}=MY\]
for some $M\in\mathrm{GL}(2,\R)$. Write $UQU^{-1}=AQ+BY$. The two commutators $[Q_i,Y_j]$ and $[Q_i,Q_j]$ give, respectively,
\[AM^T=I,\qquad AB^T=BA^T .\]
Putting $D=BM^{-1}$, we can therefore write
\[UYU^{-1}=MY,\qquad UQU^{-1}=M^{-T}Q+D MY,\qquad D=D^T .\]
It suffices now to rotate the $b$-plane through a right angle. This acts on both $Q$ and $Y$ by $J=\left(\begin{smallmatrix}0&-1\\1&0\end{smallmatrix}\right)$. Hence $M,D$ commute with $J$, so belong to $\R I+\R J$. As $M$ is invertible and $D$ symmetric we can write $M=e^{-\sigma}O_\theta$, $D=cI$, where $O_\theta$ is rotation through $\theta$.

Put $(W_0f)(x,b)=e^\sigma f(x,e^\sigma O_\theta b)$. This takes $Q$ to $M^{-T}Q$ and $Y$ to $MY$. Hence
\[\Ad_{W_0^{-1}U}(Q,Y)=(Q+cY,Y).\]
Since $i[N_0,Q]=Y$ and $[N_0,Y]=0$, this is the action of $e^{icN_0}$. Its two metaplectic lifts are $\pm e^{icN_0}$, which proves the assertion.
\end{proof}

\begin{corollary}\label{cor:actions}
The freedom of the metaplectic frame at the seed is
\[W=\pm e^{i\theta L_{\mathrm{rot}}}
          e^{i\sigma L_{\mathrm{scale}}}e^{icN_0}.\]
In particular
\[
 WYW^{-1}=e^{-\sigma}O_\theta Y,\qquad
 WQW^{-1}=e^{\sigma}O_\theta Q+c\,WYW^{-1}.
\]
\end{corollary}

\begin{proposition}\label{prop:derived}
At $\mathcal B=U\A_0U^{-1}$, $U\in\Mp(4,\R)$, the derived algebra of the quadratic normalizer is the line
\[\mathfrak d_{\mathcal B}=[\mathfrak h_{\mathcal B},\mathfrak h_{\mathcal B}]
    =\R(UN_0U^{-1}).\]
\end{proposition}
\begin{proof}
By Corollary~\ref{cor:actions}, $WN_0W^{-1}=e^{-2\sigma}N_0$. Differentiating, and using the commutativity of rotations and dilations, we have
\[
 \{L_{\mathrm{rot}},L_{\mathrm{scale}}\}=\{L_{\mathrm{rot}},N_0\}=0,\qquad
 \{L_{\mathrm{scale}},N_0\}=2N_0.
\]
Conjugation by $U$ sends $\mathfrak h_0$ onto $\mathfrak h_{\mathcal B}$ and intertwines the bracket.
\end{proof}

\begin{corollary}\label{cor:dimensions}
The orbit $\OO$ is ten-dimensional and $\FF$ is seven-dimensional. The fibres of $r$ have dimension three. The map $\mathcal B\mapsto L(\mathcal B)$ is a submersion of $\FF$ onto $\Lag(V)$ with four-dimensional fibres.
\end{corollary}
\begin{proof}
By Lemma~\ref{lem:retraction} the two stabilizer calculations give
\[\dim\OO=5+10-2-3=10,\qquad \dim\FF=10-3=7.\]
Each fibre of $r$ has dimension $5-2=3$.

For each symmetric $H$, conjugation by $\exp(-iQ^THQ/(2C))$ sends $Y$ to $Y+HQ$ and fixes $Q$, since the first bracket is $HQ$ and the next one vanishes. This supplies a smooth local section of the map $\mathcal B\mapsto L(\mathcal B)$. By equivariance it is a submersion throughout the orbit, since symplectic bases extend Lagrangian bases. Its fibres therefore have dimension $7-3=4$.
\end{proof}

Now a dimension count reveals a mismatch. There is a three-parameter family of planes $L_H$, and a seven-parameter family of fixed algebras. Therefore the fixed algebra contains more information than its associated Lagrangian plane.

\section{Plane waves}\label{sec:waves}

In this section we identify the contact condition whose maximal regular integral manifolds are locally precisely the plane wave spacetimes. For convenience of computation, we split the identification of a plane wave into two parts. First, we identify the points of a plane wave along the central null geodesic with certain point algebras. Then we obtain the other point algebras off the central null geodesic by using the Heisenberg translations. The contact condition boils down to a geometric postulate, that the first derived algebra of the quadratic normalizer of a point should continue to normalize the point to first order as the point moves up the central null geodesic. We show how this leads directly to an encoding of the Jacobi equation, and then recover the conformal structure of a plane wave through a natural incidence condition.

\subsection{The geometric postulate}

Suppose we have a smooth one-parameter family $\mathcal B(u)\in\mathcal F$ of fixed algebras. Choose a smooth generator $N_{\mathcal B}(u)$ of the derived line $\mathfrak d_{\mathcal B(u)}$.

\begin{definition}\label{def:postulate}
We demand that the distinguished symmetry $N_{\mathcal B}(u)$ should belong to $\mathfrak h_{\mathcal B(u)}$ to first order, i.e.,
\begin{equation}\label{eq:postulate}
 N'_{\mathcal B}(u)\in\mathfrak h_{\mathcal B(u)}.
\end{equation}
In addition, we require non-degeneracy in the sense that
\begin{equation}\label{eq:nondegenerate}
 \{N'_{\mathcal B}(u),N_{\mathcal B}(u)\}\ne0 .
\end{equation}
We call such a curve regular and admissible.
\end{definition}

\begin{lemma}\label{lem:regularity}
These conditions are independent of a $u$-dependent nonzero rescaling of $N_{\mathcal B}$. Taking a nonnegative generator of the line and orienting the curve suitably, we have
\[
 \{N'_{\mathcal B},N_{\mathcal B}\}=\lambda N_{\mathcal B},
 \qquad \lambda>0 .
\]
\end{lemma}
\begin{proof}
The derived line is an ideal in $\mathfrak h_{\mathcal B}$, so the bracket belongs to that line. Now $(fN)'=fN'+f'N$ and $\{(fN)',fN\}=f^2\{N',N\}$. This proves the first assertion. The nonnegative ray is distinguished since $N_0$ is nonnegative. For such a choice $\lambda$ cannot change sign on an interval, so we can assume $\lambda>0$ by replacing $u$ by $-u$ if necessary.
\end{proof}

Choose a metaplectic moving frame to represent the algebra $\mathcal B(u)$, that is, a unitary $U(u)\in\Mp(4,\R)$ such that
\[\mathcal B(u)=U(u)\A_0U(u)^{-1}.\]
Such a lift exists on an interval since $\FF$ is a homogeneous space. The self-adjoint generator of the moving frame is $F=iU^{-1}U'$, with differentiation on $\mathscr D$. The moving frame also fixes the scale of $N_{\mathcal B}=UN_0U^{-1}$. Differentiating, we have
\[N'_{\mathcal B}=U\{F,N_0\}U^{-1}.\]
The geometric postulate in terms of the moving frame is therefore
\begin{equation}\label{FN0-bracket}
 \{F,N_0\}\in\mathfrak h_0 .
\end{equation}

For instance, in flat space the central null geodesic is given by $U(u)=e^{-iuT_0}$, where $T_0=Q^TQ/(2C)=|\beta|^2$, as is seen by taking $v=y=0$ in \eqref{eq:flat-mode}. In this case $\{T_0,N_0\}=L_{\mathrm{scale}}$ and $\lambda=2$.

To determine the algebraic meaning of the postulate, we write down the most general quadratic self-adjoint generator $F\in\mathfrak q$. We have
\[F=\frac1{2C}\bigl(Q^TAQ+Q^TBY+Y^TB^TQ+Y^TDY\bigr)\]
with $A,D$ symmetric and $B$ arbitrary, all $2\times2$ real matrices. This gives a total of ten real parameters.

\begin{proposition}\label{prop:velocity}
The condition \eqref{FN0-bracket} is equivalent to
\[A=\rho I_2,\qquad B+B^T=\beta I_2 .\]
The symmetric matrix $D$ is still unconstrained, as is the skew part of $B$. Moreover $\lambda=2\rho$ in this frame. Writing $D=\epsilon I+D_0$ with $\tr D_0=0$, the allowed generators modulo $\mathfrak h_0$ have the form
\[\rho T_0+S_{D_0},\qquad S_{D_0}=\frac{Y^TD_0Y}{2C}.\]
\end{proposition}
\begin{proof}
The bracket is
\[\{F,N_0\}
 =\frac1{2C}\bigl(Q^TAY+Y^TAQ+Y^T(B+B^T)Y\bigr).\]
Now the normalizer $\mathfrak h_0$ is spanned by $L_{\mathrm{scale}},L_{\mathrm{rot}}$ and $N_0$. The mixed term is symmetric, so has no rotation part. Comparing coefficients gives just the two conditions stated above. Then
\[\{F,N_0\}=\rho L_{\mathrm{scale}}+\beta N_0,\qquad
 \{\{F,N_0\},N_0\}=2\rho N_0 .
\]
Finally the trace part of $D$ gives a multiple of $N_0$ and can be dropped modulo $\mathfrak h_0$.
\end{proof}

We now define the transported Heisenberg generators by
\[\widehat Q=UQU^{-1},\qquad \widehat Y=UYU^{-1}.\]
A change of moving frame $U\mapsto UW$ by an element $W=W(u)$ of the metaplectic stabilizer of the seed leaves $\mathcal B(u)$ unchanged. The generator changes by
\[F\longmapsto W^{-1}FW+iW^{-1}W'.\]

\begin{proposition}\label{prop:normal-form}
For a regular admissible curve, with $\lambda>0$, we can arrange that the generator have the canonical form
\begin{equation}\label{eq:normal-form}
 F=iU^{-1}U'=\frac{Q^TQ+Y^T\K(u)Y}{2C},\qquad \K=\K^T .
\end{equation}
Equivalently, the transported generators satisfy
\begin{equation}\label{eq:Jacobi}
 \widehat Y'=\widehat Q,\qquad \widehat Q'=-\K\widehat Y .
\end{equation}
For a given parameter $u$ the normalized frame is unique up to a constant rotation and the sign of the lift.
\end{proposition}
\begin{proof}
Indeed, by Proposition~\ref{prop:velocity},
\[
 \widehat Y'=U\{F,Y\}U^{-1}
   =\rho\widehat Q+(\sigma I+\Omega)\widehat Y,
 \qquad \Omega^T=-\Omega,\quad \rho>0 .
\]
We use the freedom in the frame to make $\widehat Y'=\widehat Q$. By Corollary~\ref{cor:actions} the general change of frame is
\[
 \widetilde Y=bO\widehat Y,\qquad
 \widetilde Q=b^{-1}O\widehat Q+c\widetilde Y,
 \qquad b>0,\quad O\in\mathrm{SO}(2).
\]
Differentiating the first equation and subtracting the second gives
\[
 \widetilde Y'-\widetilde Q
 =(b\rho-b^{-1})O\widehat Q+
 \left[\left(\sigma+\frac{b'}b-c\right)I+(O'+O\Omega)O^T\right]\widetilde Y .
\]
The last matrix $(O'+O\Omega)O^T$ is skew. Thus $\widetilde Y'=\widetilde Q$ amounts to
\[b=\rho^{-1/2},\qquad c=\sigma-\frac{\rho'}{2\rho},\qquad O'=-O\Omega .\]
Only the initial rotation and the sign of the lift are left to choose.

Drop the tildes. Differentiating $\{\widehat Q_i,\widehat Y_j\}=\delta_{ij}C$ now gives $\{\widehat Q'_i,\widehat Y_j\}=0$. Thus $\widehat Q'_i$ belongs to the Lagrangian plane spanned by the $\widehat Y_j$, say $\widehat Q'=-\K\widehat Y$. Differentiating $\{\widehat Q_i,\widehat Q_j\}=0$ gives $\K_{ij}=\K_{ji}$. The quadratic in \eqref{eq:normal-form} has just this action on the frame, which determines it by Proposition~\ref{prop:mp}.
\end{proof}

In $V$ the frame in \eqref{eq:Jacobi} gives the canonical symplectic lift of the curve $u\mapsto L(\mathcal B(u))$ of Lagrangian planes. In this frame its Lagrange--Schwarzian is $2\K$~\cite[Theorems~20 and~21]{HSPW4}.

\subsection{Recovering plane waves}

On an interval on which the Lagrangian planes $L(\mathcal B(u))$ belong to the graph chart, write
\[\widehat Y=E(u)(Y+H(u)Q),\qquad H=H^T .\]
Here $E$ is invertible, since the components of $\widehat Y$ form a basis of $L(\mathcal B(u))$.

\begin{proposition}\label{prop:rosen}
The matrix $E$ is a Lagrangian matrix of solutions of the Jacobi equation, and
\[E''+\K E=0,\qquad (EH)''+\K(EH)=0,\qquad E^TE'=E'^TE .\]
The Rosen metric $g=2\, d u\, d v- d y^Th(u)\, d y$ with $h=E^TE$ has inverse kernel $H'=h^{-1}$.
\end{proposition}
\begin{proof}
The Jacobi equation on $\widehat Y$ gives the two second order equations by comparing coefficients of $Y$ and $Q$. Differentiating $\widehat Y$ once gives
\[\widehat Q=E'(Y+HQ)+EH'Q .\]
Substituting this into the canonical commutation relations $[\widehat Q_i,\widehat Y_j]=iC\delta_{ij}$ and $[\widehat Q_i,\widehat Q_j]=0$, respectively, gives
\[EH'E^T=I,\qquad EH'E'^T=E'H'E^T .\]
The first gives $H'=E^{-1}E^{-T}=h^{-1}$. The second then says that $R=E'E^{-1}$ is symmetric, equivalently $E^TE'=E'^TE$.
\end{proof}

To compare with the description by Jacobi fields in~\cite[Section~2.2]{HSPW3}, associate to $a^TQ+b^TY$ the solution $J(t)=E(t)(H(t)b-a)$. Then $J(u)=0$ precisely when $a=H(u)b$, i.e., when $a^TQ+b^TY\in L(\mathcal B(u))$.

To restore the other spacetime coordinates, we move a point algebra $\mathcal B(u)$ off the central null geodesic with a Heisenberg displacement. The wavefront itself is intrinsically defined, being the fibre
\[r^{-1}(\mathcal B(u))=G\cdot\mathcal B(u)\simeq G/G_{\mathcal B(u)} .\]
The choice of a Lagrangian complement to $L(\mathcal B(u))$ common to the interval gives Rosen coordinates on these wavefronts.

\begin{lemma}\label{lem:displace}
In the graph chart every point of the wavefront is uniquely of the form
\begin{equation}\label{eq:displacement}
 \A(u,v,y)=e^{-i(vC+y^TQ)}\mathcal B(u)e^{i(vC+y^TQ)} .
\end{equation}
The dilation acts by $(u,v,y)\mapsto(u,e^{2t}v,e^ty)$, and the little Heisenberg group acts by isometries of $g$.
\end{lemma}
\begin{proof}
Here we have taken the $Q$-plane as complement. Right multiplication by an element of the stabilizer generated by $Y+HQ$ eliminates the $Y$ component of a Heisenberg displacement in exactly one way. This leaves a unique $Q$ component and a central component, giving \eqref{eq:displacement}. The group law shows that these coordinates are smooth. The action of the dilation follows from the weights of $Q$ and $C$.

The $Q,C$ displacements are ordinary translations in $y,v$. Moving $e^{-is^TY}$ past the $Q$ displacement and cancelling the stabilizer component gives
\[(y,v)\longmapsto
 (y-Hs,\ v-s^Ty+\tfrac12 s^THs).
\]
This preserves $g$ by direct substitution, since $hH'=I$.
\end{proof}

\subsection{Incidence}

The \emph{sky} of a point is the family of null geodesics through it~\cite{NatarioTod}. We shall recover the conformal structure from the incidence of skies restricted to rays transverse to the wavefronts. The original dilation fixes the central null geodesic pointwise. Its Heisenberg conjugates fix the other transverse null geodesics. This motivates the following definitions.

Let $\Sigma=\hat d+\mathfrak n$, an affine subspace of the conformal Heisenberg algebra $\widetilde{\mathfrak n}$ obtained by adjoining the dilation $\hat d$ to $\mathfrak n$ as a semidirect product. Inside $\widetilde{\mathfrak n}$ the stabilizer of a point algebra $\A$ is
\[\mathfrak g_{\A}=\{X\in\widetilde{\mathfrak n}:
   e^{-itX}\A e^{itX}=\A\text{ for all }t\}.
\]

\begin{definition}\label{def:sky}
The sky at $\A$ is $\Sigma_{\A}=\Sigma\cap\mathfrak g_{\A}$. Two points $\A$ and $\A'$ are transversally null related if their skies are incident, i.e.,
\[\A\sim\A'\quad\Longleftrightarrow\quad
 \Sigma_{\A}\cap\Sigma_{\A'}\ne\varnothing .\]
\end{definition}

\begin{lemma}\label{lem:sky}
The affine space $\Sigma$ is the orbit $\Ad_G\hat d$. The skies are equivariant under the Jacobi group. In the graph chart at $\A=\A(u,v,y)$ we have
\begin{equation}\label{eq:sky}
 \Sigma_{\A}=\{\hat d+(Hb-y)^TQ+b^TY+(b^Ty-2v)C:b\in\R^2\}.
\end{equation}
These are Legendrian two-planes in $\Sigma$ for the contact form $\vartheta= d c+a^T d b-b^T d a$ in the coordinates $\hat d+a^TQ+b^TY+cC$.
\end{lemma}
\begin{proof}
For $X\in V$ the weights give
\[\Ad_{e^{-i(X+vC)}}\hat d=\hat d-X-2vC .\]
The next bracket vanishes. This proves the orbit assertion. The metaplectic group fixes $\hat d$ and preserves $\mathfrak n$, so the Jacobi group preserves $\Sigma$ and carries skies into skies.

At the fixed algebra $\mathcal B(u)$ we have $\Sigma_{\mathcal B}=\hat d+L_H$. Conjugating by the displacement in \eqref{eq:displacement} sends $\hat d$ to $\hat d-y^TQ-2vC$ and $Y$ to $Y+yC$, leaving $Q,C$ fixed. This gives \eqref{eq:sky}. Finally $d\vartheta=2\sum_i d a_i\wedge d b_i$ is non-degenerate on $\ker\vartheta$, and on a sky we have
\[\vartheta=y^T d b+(Hb-y)^T d b-b^TH\, d b=0\]
by symmetry of $H$.
\end{proof}

In particular, $T_{\hat d}\Sigma_{\mathcal B(u)}=L(\mathcal B(u))$. This is the description of the tangent space to a sky by vanishing Jacobi fields in~\cite[Section~4.3, equation~(4.8)]{HSPW6}.

\begin{theorem}\label{thm:incidence}
The elements of $\Sigma$ label precisely the null geodesics transverse to the wavefronts, and the sky at a point consists of those passing through it. For two points with $u\ne u'$ the incidence relation is
\begin{equation}\label{eq:rosen-cone}
 2\Delta v=\Delta y^T(\Delta H)^{-1}\Delta y,
\end{equation}
where $\Delta H=H(u)-H(u')$, $\Delta v=v-v'$ and $\Delta y=y-y'$. The remaining null rays are the orbits of the centre of $G$. Together these determine the conformal structure of the Rosen metric.
\end{theorem}
\begin{proof}
By \eqref{eq:sky} a fixed element $\hat d+a^TQ+b^TY+cC$ belongs to the skies of precisely the points
\[y=H(u)b-a,\qquad 2v=b^Ty-c .\]
Thus $hy'=b$ and $2v'=y'^Thy'$. These are the first integrals of the transverse null geodesic equations. Indeed $v$ is cyclic, so $u$ is affine and can be used as parameter. The two cyclic coordinates $y$ give the constant $b$, and nullity gives the second equation. The remaining equation $v''=-y'^Th'y'/2$ follows by differentiation. Conversely, integration gives exactly the curves displayed above.

Thus two skies are incident precisely when
\[\Delta H b=\Delta y,\qquad b^T\Delta y=2\Delta v\]
for some $b\in\R^2$. Because $H'>0$, $\Delta H$ is definite when $u\ne u'$, and eliminating $b$ gives \eqref{eq:rosen-cone}, the transverse null cone of~\cite[Theorem~10, equation~(13)]{HSPW1}. At constant $u$ nullity forces $y$ to be constant, giving the orbits of $C$. The infinitesimal cone is therefore
\[2\, d u\, d v- d y^Th(u)\, d y=0,\]
which determines the conformal structure.
\end{proof}

\subsection{The contact condition and maximality}

We have so far imposed the geometric postulate only on curves of fixed algebras. What does it mean for a family of point algebras? For each point $\A$ we have the fixed algebra $\mathcal B=r(\A)$ on the same wavefront. So we can simply impose the postulate on the motion of $\mathcal B$.

Let $\mathcal E_{\mathcal B}$ consist of the tangent vectors $X$ at $\mathcal B$ for which $d N(X)\in\mathfrak h_{\mathcal B}$, where $N$ is a local generator of the derived line. By Lemma~\ref{lem:regularity} this is independent of the choice of generator. By Proposition~\ref{prop:velocity} it is a three-plane.

\begin{definition}\label{def:integral}
A family of point algebras in $\OO$ satisfies the contact condition if its tangent spaces are carried into $\mathcal E$ by $d r$. It is regular if at each point some tangent vector projects to a direction satisfying \eqref{eq:nondegenerate}.
\end{definition}

\begin{lemma}\label{lem:projected-normalizer}
The image of the infinitesimal normalizer of $\A$ in the Jacobi algebra modulo $\mathfrak n$ is $\mathfrak h_{r(\A)}$.
\end{lemma}
\begin{proof}
At a fixed algebra this follows from Lemma~\ref{lem:retraction}. Now $\A$ is obtained from $r(\A)$ by a Heisenberg displacement, and this acts trivially modulo $\mathfrak n$.
\end{proof}

We return to the four parameters in Corollary~\ref{cor:dimensions}. Through the $Y$-plane we have the curve of Lagrangian planes belonging to the flat central null geodesic,
\[L_{tI}=\Span_{\R}\{Y_1+tQ_1,Y_2+tQ_2\}.\]
If $\mathcal B=U\A_0U^{-1}$, transport the whole curve by $\Ad_U$, marking its point at $t=0$. Replacing $U$ by $UW$ as in Corollary~\ref{cor:actions} makes the change
\[W(Y+tQ)W^{-1}=e^{-\sigma}(1+ct)O_\theta
                  \left(Y+\frac{e^{2\sigma}t}{1+ct}Q\right).
\]
So the marked curve near $L(\mathcal B)$ is independent of the lift. Only its parameter has changed.

\begin{lemma}\label{lem:jets}
Taking the unparametrized second jet of this curve identifies $\FF$ locally with the space of second jets of curves of Lagrangian planes with positive tangent. Under the identification $\mathcal E$ is the usual contact system.
\end{lemma}
\begin{proof}
Use $t=\tfrac12\tr H$ as local parameter, permissible since the tangent is positive. Write
\[H=tI+H_0,\qquad H_1=\frac{dH_0}{dt},\qquad H_2=\frac{dH_1}{dt}.\]
The plane gives $t,H_0$. The two tracefree symmetric matrices $H_1,H_2$ supply the four further parameters.

We compute the differential at the seed. For $F$ with blocks $A,B,D$ as in Proposition~\ref{prop:velocity},
\[\{F,Y+tQ\}=(A-tB^T)Q+(B-tD)Y .\]
To retain the graph basis subtract $(B-tD)(Y+tQ)$. Thus the variation of the graph is
\[\delta H(t)=A-t(B+B^T)+t^2D .\]
The change of parameter has no effect on the first variation of $H_0$, since $H_0$ vanishes along the reference curve. Denoting tracefree parts by a subscript $0$, we obtain at the marked point
\[
 (\delta H,\delta H_1,\delta H_2)
     =\bigl(A,-(B+B^T)_0,2D_0\bigr).
\]
This map is onto and has kernel $\mathfrak h_0$. It proves the local identification.

The contact equations are $dH_0=H_1\,dt$ and $dH_1=H_2\,dt$. At the seed they require $A_0=(B+B^T)_0=0$, exactly the postulate of Proposition~\ref{prop:velocity}. The construction is equivariant, so this suffices.
\end{proof}

\begin{theorem}\label{thm:maximum}
The locally maximal regular integral manifolds of the contact condition in $\OO$ are four-dimensional. They are locally the inverse images under $r$ of regular admissible curves in $\FF$. With the incidence of skies they are conformal Rosen plane waves.
\end{theorem}
\begin{proof}
On a regular integral manifold $M$ pull back the jet coordinates of Lemma~\ref{lem:jets} by $r$, taking $r(p)$ as seed for some $p\in M$. We claim that the single condition $dt(V)=1$ on $V\in T_pM$ determines $dr(V)$ uniquely. There is at least one such $V$ by regularity, since $dt(V)$ is the coefficient of $T_0$ in Proposition~\ref{prop:velocity}.

Indeed, let $V,W$ be two such tangents, with projections represented by $T_0+S_A,T_0+S_B$, where $A,B$ are symmetric and tracefree. The lemma gives $V(H_2)=2A$, $W(H_2)=2B$. But on $M$ we have $dH_1=H_2\,dt$, whence
\[0=d^2H_1(V,W)=(dH_2\wedge dt)(V,W)=2(A-B).\]
Thus $A=B$. In the Lie algebra the same difference, up to sign, gives the tracefree symmetric mixed term excluded by \eqref{FN0-bracket},
\[\{T_0+S_A,T_0+S_B\}
    =\frac{Q^T(B-A)Y+Y^T(B-A)Q}{2C}.
\]

If $dt(Z)=0$, apply the claim to $V$ and $V+Z$. We get $dr(Z)=0$, so $r$ has rank one on $M$ and locally projects $M$ onto a regular admissible curve.

Conversely, we can take the entire inverse image of the curve, since the contact condition is pulled back by $r$. This adds the three dimensions of the Heisenberg orbit to the one parameter of the curve and proves the maximality assertion. Proposition~\ref{prop:rosen} and Theorem~\ref{thm:incidence} give the Rosen metric up to scale.
\end{proof}

\begin{theorem}\label{thm:converse}
On any regular Rosen chart of a plane wave, \eqref{eq:displacement} embeds the whole chart in $\OO$ as a locally maximal family. In particular the Rosen interval may be maximal.
\end{theorem}
\begin{proof}
Let $h(u)=h(u)^T>0$ be the given Rosen matrix. Take a symmetric primitive $H$ of $h^{-1}$, the constant of integration fixing the labelling of the boosts. The two requirements $E^TE=h$ and $E^TE'=E'^TE$ suggest solving the linear equation
\[E'=\tfrac12 E h^{-1}h',\qquad E(u_0)^TE(u_0)=h(u_0),\qquad \det E(u_0)>0 .
\]
It has a solution on the whole interval. To verify the first requirement observe that $E^TE$ and $h$ solve the same initial value problem
\[X'=\tfrac12(h'h^{-1}X+Xh^{-1}h'),\qquad X(u_0)=h(u_0).\]
The second follows at once, since $E^TE'=h'/2$.

Put $R=E'E^{-1}=\tfrac12 E^{-T}h'E^{-1}$, which is symmetric. Since $EH'=E^{-T}$, we have
\[
 \widehat Y=E(Y+HQ),\qquad
 \widehat Q=\widehat Y'=E^{-T}Q+R\widehat Y .
\]
This frame is symplectic. Indeed we have made a shear by $H$, a change of basis by $E$ with the contragredient change on the complementary plane, and a shear by $R$. Since $(E^{-T})'=-R E^{-T}$, differentiating once more gives
\[\widehat Q'=(R'+R^2)\widehat Y=-\K\widehat Y,\qquad \K=-E''E^{-1}.\]
Thus $E$ and $EH$ solve the same Jacobi equation. On the interval take a metaplectic lift $U$ of this frame. Its generator is \eqref{eq:normal-form}, so $\mathcal B(u)=U\A_0U^{-1}$ satisfies the postulate with $\lambda=2$. By Theorem~\ref{thm:maximum} we get a locally maximal family, with the prescribed conformal structure since $H'=h^{-1}$.

Two oriented choices of $E(u_0)$ differ by a constant left rotation, which by uniqueness applies to all of $E$. This is a change of frame by a seed stabilizer. If $u=f(s)$ with $f'>0$, take
\[
 \widetilde H=H\circ f,\qquad
 \widetilde E=(f')^{-1/2}E\circ f .
\]
Then $\widetilde Y=(f')^{-1/2}\widehat Y\circ f$ and $\widetilde Q=\widetilde Y'$ is $\sqrt{f'}\,\widehat Q\circ f$ plus a scalar multiple of $\widehat Y\circ f$. This is a scale and a shear in the seed frame. Thus we obtain the same algebras, and the recovered metric is $(f')^{-1}$ times the pullback.

Finally $r(\A)$ recovers $\mathcal B$, and $L(\mathcal B)$ recovers $H$ in the graph chart. Since $(\tr H)'>0$, this recovers $u$ smoothly on the whole interval. In the sky \eqref{eq:sky} the unique entry with $b=0$ gives $a=-y$ and $c=-2v$. These recoveries are smooth by the graph description, giving a smooth inverse on the image.
\end{proof}

\section{Helicity-generating fields}\label{sec:fields}

In \cite{HSTwistorHeisenberg}, we showed how to construct helicity-generating fields using Fock vectors on the Heisenberg group. Given a Fock datum $G$, we constructed a field $\Psi_G(x;s,\bar s)$ depending on a point $x$ of compactified Minkowski space and a spinor $s$ at $x$. The master equation implies that the pure Taylor coefficients of $\Psi_G$ in $s$ or $\bar s$ are zero rest-mass fields. The mixed coefficients are obtained by differentiation in $x$. Equivariance of the construction also means that the entire field is already encoded by a Fourier datum at a single point $x_0$, via the Schr\"odinger representation. In this section we show how to translate this into the MASA language, and then how to generalize it to plane waves.

\subsection{Fock data on the Heisenberg group}

We return to the eight-dimensional symplectic space $\VF$. In the notation of Section~\ref{sec:flat}, put $r= i\omega$ and $\xi=\pi$ for the two twistor components. In these coordinates
\[
 \VF=\C^2\oplus\C^2,\qquad
 P_x=\{(x\xi,\xi):\xi\in\C^2\},\qquad x=x^\dagger .
\]
The class of $(r,\xi)$ modulo $P_x$ has representative $(s,0)$, with $s=r-x\xi$. Thus the spinor fibre in this description is $\VF/P_x$.

Write $r\cdot\xi=\Re(r^\dagger\xi)$. To use right translations with central character one, take the alternating form in the group law to be
\begin{equation}\label{eq:Fock-sign}
 \OmF((r,\xi),(r',\xi'))=\xi\cdot r'-r\cdot\xi'
    =-\Im\langle(- i r,\xi),(- i r',\xi')\rangle .
\end{equation}
Thus $\OmF=-\Omega$ in the indicated coordinates. We shall check the identification with the Weyl translations below. The twistor Heisenberg group is $\Heis=\mathrm U(1)\times\VF$ with product
\[(c,v)(c',v')=(cc'e^{\pi i\OmF(v,v')},v+v').\]
Use Lebesgue measure on $\VF$ and give the central circle total mass one. For Schwartz functions $f,g$ on $\Heis$ put
\[
 (f*g)(h)=\int_{\Heis} f(a)g(a^{-1}h)\, d a,\qquad
 L_b f(h)=f(b^{-1}h),\quad R_b f(h)=f(hb).
\]

\begin{lemma}\label{lem:convolution}
We have
\[L_b(f*g)=(L_bf)*g,\qquad R_b(f*g)=f*(R_bg).\]
If $f$ and $g$ have central character one, so does their convolution. Writing $f(c,v)=cf^\circ(v)$, we have
\begin{equation}\label{eq:twisted}
 (f*g)^\circ(y)=\int_{\VF}e^{\pi i\OmF(y,x)}
              f^\circ(x)g^\circ(y-x)\, d x .
\end{equation}
\end{lemma}
\begin{proof}
  Routine. The first identities follow by change of variables; the last by pulling the twisted central character out of the convolution.
\end{proof}

Choose a symplectic complex structure $J$ commuting with $K$, positive in the sense that $g_J(v,w)=\OmF(v,Jw)$ is positive definite. The Fock vacuum and the datum $G$ satisfy
\[
 \eta_J(c,v)=c\,e^{-\pi g_J(v,v)/2},\qquad
 \eta_J*G=G,\qquad G(c,v)=cG(1,v).
\]
We carry out the integrations on Schwartz data. We write $J_{ i}$ and $J_{- i}$ for the eigenspaces in the complexification of $\VF$, extending $g_J$ and $\OmF$ complex bilinearly.

\begin{lemma}\label{lem:induction}
The Gaussian vacuum $\eta_J$ is the unique holomorphic lift of the constant function $1$ on $J_{ i}$ to the complexified Heisenberg group with central character one and left invariance under $J_{- i}$. More generally, a Fock datum $G$ is the lift of a holomorphic function on $J_{ i}$ in the same way.
\end{lemma}
\begin{proof}
Write $v=a+b$ with $a\in J_{ i}$ and $b\in J_{- i}$. Since $(1,b)(1,a)=(e^{\pi i\OmF(b,a)},v)$, the two requirements give
\[G^\circ(a+b)=e^{-\pi i\OmF(b,a)}G^\circ(a)
             =e^{-\pi g_J(v,v)/2}G^\circ(a).
\]
Here $g_J(v,v)=2 i\OmF(b,a)$. This proves uniqueness and gives the asserted lift by multiplication. In particular the constant $1$ gives $\eta_J$.

Conversely, in $\eta_J*G=G$ use \eqref{eq:twisted} and change the integration variable to the argument $t$ of $G$. Then
\[G^\circ(v)=e^{-\pi g_J(v,v)/2}
    \int_{\VF} e^{-\pi g_J(t,t)/2-2\pi i\OmF(a,t)}
                          G^\circ(t)\, d t ,
 \qquad a=\tfrac12(v- i Jv).
\]
The integral is entire in $a$ by Gaussian decay. This is the required left $J$-holomorphic extension.
\end{proof}

The Fourier transform relative to a flat point $P$ is integration over the corresponding abelian subgroup~\cite[Definition~4]{HSPW5}. In a density frame on $P$, this gives
\[I_G(P,h)=(\delta_P*G)(h)
     =\int_P G\big((1,\lambda)^{-1}h\big)\, d\lambda .
\]
A class in $\VF/P$ labels the spinor. We choose a representative $s$ and put $h_s=(1,s)$. In the affine chart we use $h_s=(1;(s,0))$.

\begin{lemma}\label{lem:incidence-character}
The functional $I_G(P,h)$ is left $P$-invariant in $h$. For $v\in\VF$ write $R_v=R_{(1,v)}$. Then
\[
 R_vR_w=e^{2\pi i\OmF(v,w)}R_wR_v,\qquad
 I_{R_\lambda G}(P,h_s)=\chi_s(\lambda)I_G(P,h_s),\quad
 \chi_s(\lambda)=e^{2\pi i\OmF(s,\lambda)},\quad\lambda\in P .
\]
The spinors in $\VF/P$ label all the unitary characters of $P$. Changing the representative $s$ changes the functional only by a phase.
\end{lemma}
\begin{proof}
  The first assertion follows by left-invariance of the convolution by a left-invariant current. The second follows by a change of variables moving the $(1,\lambda)$ past the $h_s$ and using left-invariance.

  Finally $P$ is Lagrangian, so $\OmF$ identifies $\VF/P$ with the real dual of $P$. For $\mu\in P$ we have $h_{s+\mu}=e^{\pi i\OmF(s,\mu)}(1,\mu)h_s$, which gives the last assertion by left invariance.
\end{proof}

In particular the right translations belonging to $P$ commute. The associated point algebra is their double commutant
\[\A_P=\{R_v:v\in P\}'' .\]
We shall need to fix the normalization of the joint eigenfunctionals. It is convenient to do this at the same time as passing to the Schr\"odinger representation.

\subsection{The vacuum determinant}

For the moment use $k\in\C^2$ for the Fourier variable dual to $s$ under the real pairing $k\cdot s$. To a function $F$ of central character one associate the kernel
\begin{equation}\label{eq:Schr-kernel}
 T_F(q,k)=\int_{\C^2}e^{-\pi i(q+k)\cdot r}
                     F^\circ(r,k-q)\, d^4r .
\end{equation}

\begin{proposition}\label{prop:fock-coefficient}
There is a unit vector $\varphi_J$ determined up to a phase by $J$, such that every Fock datum has the form
\begin{equation}\label{eq:Fock-coefficient}
 G^\circ(r,\xi)=\int_{\C^2}\overline{\varphi_J(q)}\,
        e^{2\pi i(q+\xi/2)\cdot r}\AF(q+\xi)\, d^4q .
\end{equation}
Once the phase is fixed, $G\mapsto\AF$ is a unitary isomorphism of the Fock space onto $L^2(\C^2)$. Right translation by $(r,\xi)$ acts on the amplitude by
\begin{equation}\label{eq:Schr-action}
 (\rho(r,\xi)A)(k)=e^{2\pi i(k+\xi/2)\cdot r}A(k+\xi).
\end{equation}
\end{proposition}
\begin{proof}
The change of variables $(q,k)\mapsto((q+k)/2,k-q)$ has absolute Jacobian one. So \eqref{eq:Schr-kernel} is unitary by Plancherel. Moreover
\[T_{F*G}(q,k)=\int_{\C^2}T_F(q,t)T_G(t,k)\, d^4t .\]
Indeed, put $(r,\xi)=(r_1+r_2,k-q)$ and take the first argument in \eqref{eq:twisted} to be $(r_1,t-q)$. The two Fourier factors combine to give the exponent $-\pi i((q+t)\cdot r_1+(t+k)\cdot r_2)$.

Now $\eta_J^*=\eta_J$ and $\eta_J*\eta_J=\eta_J$. For the latter, in \eqref{eq:twisted} put $x=y/2+t$. The product of the Gaussians gives $e^{-\pi g_J(y,y)/4}e^{-\pi g_J(t,t)}$, and integrating the second factor against $e^{\pi i\OmF(y,t)}$ gives another $e^{-\pi g_J(y,y)/4}$. Here $\det_{\R}g_J=1$ in our symplectic coordinates and $J$ is an isometry of $g_J$.

Thus $T_{\eta_J}$ is an orthogonal projection, since inversion and complex conjugation of $F$ give the adjoint kernel. Its squared Hilbert--Schmidt norm is $\|\eta_J\|_2^2=\int e^{-\pi g_J(v,v)}\, d v=1$, so its rank is one. Write
\[T_{\eta_J}(q,k)=\overline{\varphi_J(q)}\varphi_J(k).\]
We may take $\varphi_J(0)>0$, since $T_{\eta_J}(0,0)>0$. The condition $T_{\eta_J}T_G=T_G$ now says exactly that $T_G(q,k)=\overline{\varphi_J(q)}\AF(k)$. Fourier inversion gives \eqref{eq:Fock-coefficient}, and $\|G\|_2=\|\AF\|_2$. Conversely every such kernel gives a Fock datum. Substitution of $h(1;(r,\xi))$ in \eqref{eq:Fock-coefficient} gives \eqref{eq:Schr-action}.
\end{proof}

Write $\alpha_J(P)$ for the vacuum factor and $a_J(P)$ for its coefficient in the chosen frame. We use the normalization
\[\Psi_G(x,s)\otimes\alpha_J(P_x)=I_G(P_x,h_s),\qquad
 \Psi_G(x,s)=\frac{I_G(P_x,h_s)}{a_J(P_x)}.\]
The following calculation determines the factor, including its phase in the affine chart.

\begin{proposition}\label{prop:vacuum-factor}
With respect to Lebesgue measure $d^4\xi$ on the graph $P_x$, the vacuum factor and the helicity-generating field are given by
\begin{align}
 a_J(P_x)&=\int_{\C^2}e^{-\pi i q^\dagger xq}
             \overline{\varphi_J(q)}\,d^4q,
             \label{eq:a-J}\\
 \Psi_G(x,s)&=\int_{\C^2}e^{\pi i k^\dagger xk+2\pi i k\cdot s}
             \AF(k)\,d^4k.
             \label{eq:affine-Fock}
\end{align}
In particular, the vacuum factor is the complex conjugate of the vacuum field at $s=0$, and
\[|a_J(P_x)|^2=I_{\eta_J}(P_x,1)>0.\]
For $J_0(r,\xi)=(\xi,-r)$, choosing $\varphi_{J_0}(0)>0$, we have
\[a_{J_0}(P_x)=\frac{2}{\det_{\C}(I+ix)}.\]
\end{proposition}
\begin{proof}
Put $e_x(k)=e^{\pi i k^\dagger xk}$. Multiplication by $e_x$ reduces the action of $P_x$ to ordinary translation, since by \eqref{eq:Schr-action}
\[e_x(q)(\rho(x\xi,\xi)\AF)(q)
       =(e_x\AF)(q+\xi).\]
Thus by \eqref{eq:Fock-coefficient},
\[
 G^\circ(x\xi,\xi)=\int_{\C^2}
       \overline{(e_x\varphi_J)(q)}\,
       (e_x\AF)(q+\xi)\,d^4q.
\]
Integrating with respect to $\xi$, we have
\[
 I_G(P_x,1)=
 \overline{\int_{\C^2}(e_x\varphi_J)(q)\,d^4q}
 \int_{\C^2}(e_x\AF)(k)\,d^4k.
\]
The first factor is just $a_J(P_x)$. Putting $G=\eta_J$, we have $A_{\eta_J}=\varphi_J$, so
\[
 |a_J(P_x)|^2=I_{\eta_J}(P_x,1)
   =\int_{P_x}e^{-\pi g_J(\lambda,\lambda)/2}\,d\lambda>0.
\]
In particular, $|a_J|$ is a half-density on $P_x$, since its square is linear in the measure. By \eqref{eq:a-J}, changing the phase of $\varphi_J$ by $\theta$ changes that of $a_J$ by $-\theta$.

Now
\[I_G(P_x,h_s)=I_{R_{h_s}G}(P_x,1),\]
and by \eqref{eq:Schr-action} the effect of $R_{h_s}$ is to multiply $\AF(k)$ by $e^{2\pi i k\cdot s}$. Dividing by $a_J(P_x)$ gives \eqref{eq:affine-Fock}.

For $J_0$, the Fourier transform of the Gaussian in \eqref{eq:Schr-kernel} gives
\[T_{\eta_{J_0}}(q,k)=4e^{-\pi(|q|^2+|k|^2)},\]
so $\varphi_{J_0}(q)=2e^{-\pi|q|^2}$. If $t_1,t_2$ are the eigenvalues of $x$, diagonalizing $x$ in \eqref{eq:a-J} gives
\[
 a_{J_0}(P_x)
 =2\prod_{j=1}^2\int_{\C}
       e^{-\pi(1+it_j)|z|^2}\,d^2z
 =\frac{2}{(1+it_1)(1+it_2)}
 =\frac{2}{\det_{\C}(I+ix)}.
\]
\end{proof}

At $x=0$ the incidence plane is $P_0=\{(0,\xi)\}$. For $J=J_0$, writing $G(s,\xi)=G(1;(s,\xi))$, the last proposition gives
\[
 L_s(G)=\Psi_G(0,s)=\frac12\int_{\C^2}
           e^{\pi i\Re(\xi^\dagger s)}G(s,\xi)\, d^4\xi .
\]
For fixed $s$ this is a linear functional of $G$. Allowing $s$ to vary gives the field $g(s)$ at the seed point. In general we use $L_s(G)=I_G(P_0,h_s)/a_J(P_0)$.

\begin{corollary}\label{cor:seed-identification}
The Schr\"odinger representative of $G$ is the ordinary Fourier transform of $g$,
\[\AF(k)=\int_{\C^2}e^{-2\pi i\Re(k^\dagger t)}g(t)\, d^4t .\]
The algebra $\A_P$ in this representation is the flat point algebra of Section~\ref{sec:flat}.
\end{corollary}
\begin{proof}
The first assertion is Fourier inversion in \eqref{eq:affine-Fock} at $x=0$. To compare normalizations put $q=\sqrt\pi\,k$ and $v=(- i r,\xi)$ in the original twistor coordinates. In the $q$ variables \eqref{eq:Schr-action} is just $W(- i\sqrt{2\pi}\,v)$ of Proposition~\ref{prop:weyl}. Indeed its infinitesimal generator on replacing $(r,\xi)$ by $t(r,\xi)$ and differentiating at zero is
\[ \sqrt\pi\,\xi\cdot\nabla_{q,\R}+2 i\sqrt\pi\,q\cdot r .\]
This is also obtained by substituting $- i\sqrt{2\pi}\,v$ in $- i(B_v+B_v^\dagger)/\sqrt2$, with the twistor operators in the seed representation. Multiplication by the complex scalar $- i\sqrt{2\pi}$ carries $P$ onto itself. The two families of translations therefore have the same double commutant.
\end{proof}

\subsection{Transport up the central null geodesic in flat space}

To motivate the problem of transport in a plane wave, we show how the field is transported up the central null geodesic in flat space. Recall that the seed point is
\[P_0=\Span_{\C}\{e_3,e_4\},\qquad X_0=e_3\wedge e_4 .\]
Along the central null geodesic, the moving plane is
\[
 P(u)=\Span_{\C}\{e_4,e_3- i ue_2\},\qquad
 X(u)=(e_3- i u e_2)\wedge e_4 .
\]

\begin{lemma}\label{lem:flat-transport}
Put $T_0=(Z^3)^\dagger Z^3=\bar Z_2 Z^3$ and $U_{\mathrm{flat}}(u)=e^{- i uT_0}$. Then
\[U_{\mathrm{flat}}(u)\A_0U_{\mathrm{flat}}(u)^{-1}=\A_{P(u)} .\]
The field along the central null geodesic is
\[
 \Psi_G(P(u),s)=
    \underbrace{L_s}_{\text{evaluate at the seed}}
    \bigl(\underbrace{U_{\mathrm{flat}}(u)^{-1}G}
                   _{\text{pull back to the seed}}\bigr).
\]
\end{lemma}
\begin{proof}
Here $x=\operatorname{diag}(0,u)$, so $P_x=P(u)$ and, in the notation of Proposition~\ref{prop:flat-field},
\[S_x=q^\dagger xq=u|\beta|^2=\pi u|k_2|^2 .\]
Thus $e^{-iS_x}$, which carries the seed algebra to $\A_{P_x}$, is just $U_{\mathrm{flat}}(u)$. On the other hand \eqref{eq:affine-Fock} reads
\[
 \Psi_G(P(u),s)=\int_{\C^2}e^{2\pi i k\cdot s}
              \bigl(e^{\pi i u|k_2|^2}\AF(k)\bigr)\,d^4k .
\]
The expression in parentheses is the Schr\"odinger representative of $U_{\mathrm{flat}}(u)^{-1}G$.
\end{proof}

More generally, choose a \emph{particular} $U$ with $\mathcal B=U\A_0U^{-1}$. For this choice the field at $\mathcal B$ is $s\mapsto L_s(U^{-1}G)$. We take the test space at $\mathcal B$ to be the image under $U$ of the one at the seed.

\begin{lemma}\label{lem:transport}
The transported functional $L_sU^{-1}$ is a joint eigenstate at $\mathcal B$. Its phase depends on the choice of $U$.
\end{lemma}
\begin{proof}
For $\lambda\in P_0$ we have
\[(L_sU^{-1})(UR_\lambda U^{-1})=\chi_s(\lambda)L_sU^{-1}\]
by Lemma~\ref{lem:incidence-character}. Now $Ue^{ i tN_0}$ gives the same algebra. Since $N_0=-\Delta_w/4$ in the notation below, its eigenvalue at the seed is $|s_w|^2/4$ in the rescaled spinor coordinates. The new eigenstate therefore differs by the factor $e^{- i t|s_w|^2/4}$.
\end{proof}

\subsection{Transport of the seed in a plane wave}

For a plane wave we use the normalized moving frame of Proposition~\ref{prop:normal-form}.

\begin{lemma}\label{lem:seed-chart}
Taking the initial point and frame as our seed we can arrange that
\begin{equation}\label{eq:Ham}
  i U^{-1}U'=\Ham(u)=\frac{Q^TQ+Y^T\K(u)Y}{2C},
 \qquad U(0)=I .
\end{equation}
In the Rosen chart of this frame, on the interval containing $0$ on which $E$ is invertible, we have
\[E(0)=I,\quad E'(0)=0,\qquad H(u)=\int_0^u h(t)^{-1}\, d t .\]
\end{lemma}
\begin{proof}
Given a normalized frame $U_*(u)$, apply the same metaplectic transformation $U_*(0)^{-1}$ to the whole family. This leaves $U_*^{-1}U_*'$ unchanged. Comparing coefficients in $\widehat Y(0)=Y$ gives $E(0)=I$, $H(0)=0$. The coefficient of $Y$ in $\widehat Y'(0)=Q$ gives $E'(0)=0$, and now we integrate $H'=h^{-1}$.
\end{proof}

The little Heisenberg group moves the point across each wavefront by
\[D(v,y)=e^{- i(vC+y^TQ)},\qquad U_x=D(v,y)U(u).\]
The field at $x=(u,v,y)$ is $L_s(U_x^{-1}G)$. In particular $U_x^{-1}=U(u)^{-1}D(v,y)^{-1}$.

The symplectic pairing identifies the Fourier variables dual to $\VF/P_0$ with $P_0$, since $\OmF((0,k),(s,0))=k\cdot s$. The marked dilation has weight one on $e_4$ and weight zero on $e_3$. Write
\[\sqrt\pi\, k=ze_4+we_3,\qquad z,w\in\C\simeq\R^2 .\]
Thus $(z,w)$ are the $(\alpha,\beta)$ of Section~\ref{sec:flat}. We denote the preceding affine spinor coordinate by $\sF$ and use real columns $s_z,s_w$ for the rescaled spinor $s$,
\begin{equation}\label{eq:spinor-scale}
 s=2\sqrt\pi\,\sF=2\lambda,\qquad
 2\pi\Re(k^\dagger\sF)=z^Ts_z+w^Ts_w,\qquad
  d^4 k=\pi^{-2} d^2z\, d^2w .
\end{equation}
Here the components of $s$ are the two complex numbers with real columns $s_z,s_w$. Absorb the Jacobian into the amplitude by putting
\[A_G(z,w)=\pi^{-2}\AF\bigl((z,w)^T/\sqrt\pi\bigr).\]
In the new coordinates we write $\Psi_G(x,s)$ for the same field. At $P_0$ it is
\[\Psi_G(0,s)=\int_{\R^2\times\R^2}
    e^{ i(z^Ts_z+w^Ts_w)}A_G(z,w)\, d^2z\, d^2w .
\]
By \eqref{eq:seed-fourier} this is $\psi_f(0,s/2)$ with $f=\pi^2A_G$. The unitary identification of the two $L^2$ spaces uses only the square root of the Jacobian in \eqref{eq:spinor-scale} and takes $\AF$ to $\pi A_G$.

We shall need the real matrix $M(z)$ of multiplication by $\bar z$. In the notation of Proposition~\ref{prop:little-heis},
\[
 M(z)=R_z=\begin{pmatrix}z_1&z_2\\-z_2&z_1\end{pmatrix},\qquad
 C=p=|z|^2,\qquad
 Q=\sqrt2\,M(z)w,\qquad Y=-\tfrac{i}{\sqrt2}M(z)\nabla_w .
\]

\begin{proposition}\label{prop:amplitude}
For smooth data $A_G\in\mathscr D$ the amplitude $A_u=U(u)^{-1}A_G$ along the central null geodesic obeys
\begin{equation}\label{eq:amplitude-evolution}
 - i\partial_u A_u=
 \left[|w|^2-\frac{(M(z)\nabla_w)^T\K(u)(M(z)\nabla_w)}{4p}\right]A_u,
 \qquad A_0=A_G .
\end{equation}
At $x=(u,v,y)$ put
\begin{equation}\label{eq:Xi}
 \Xi(x;z,w)=
   \Big[U(u)^{-1}\big(e^{ i(pv+y^T Q)}A_G\big)\Big](z,w).
\end{equation}
The generating field is its Fourier integral on the spinor fibre,
\begin{equation}\label{eq:field-FT}
 \Psi_G(x,s)=\int_{\R^2\times\R^2}
      e^{ i(z^T s_z+w^T s_w)}\Xi(x;z,w)\, d^2z\, d^2w .
\end{equation}
\end{proposition}
\begin{proof}
Hold $v,y$ fixed. Since $U(u)\Xi=D(v,y)^{-1}A_G$ is constant in $u$, we have
\[
 -i\partial_u\Xi=\Ham(u)\Xi,\qquad
 \Xi(0,v,y;z,w)=e^{i(pv+y^TQ)}A_G(z,w).
\]
In particular $A_u(z,w)=\Xi(u,0,0;z,w)$. Substituting for $Q,Y$ in \eqref{eq:Ham} gives \eqref{eq:amplitude-evolution}, since
\[
 \frac{Q^TQ}{2C}=\frac{w^TM(z)^TM(z)w}{p}=|w|^2,\qquad
 \frac{Y^T\K Y}{2C}=-\frac{1}{4p}\nabla_w^T M(z)^T\K M(z)\nabla_w .
\]

Multiplication by the exponential in \eqref{eq:Xi} preserves $\mathscr D$, since differentiation introduces only polynomial factors and the support in $z$ is unaltered. So does $U(u)^{-1}$ by Proposition~\ref{prop:mp}. Hence $\Xi$ is integrable and $L_s(U_x^{-1}G)$ is given by \eqref{eq:field-FT}.
\end{proof}

In the formula for $L_sU(u)^{-1}$ we write $S=E'E^{-1}$ for the matrix $R$ of Proposition~\ref{prop:rosen}.

\begin{proposition}\label{prop:explicit-phase}
In the chart of Lemma~\ref{lem:seed-chart} the field at $x=(u,v,y)$ is
\begin{equation}\label{eq:explicit-phase}
 \Psi_G(x,s)=\frac{1}{\sqrt{\det E(u)}}
   \int_{\R^2\times\R^2} A_G(z,w)\,e^{ i\Phi}\, d^2z\, d^2w ,
\end{equation}
\begin{align*}
 \Phi={}&z^T s_z+
       \underbrace{pv+\sqrt2\,y^T M(z)w}_{\text{wavefront translation}}
       +\frac{(M(z)w)^T H M(z)w}{p}\\[0.4ex]
 &+\frac{(M(z)w)^T E^{-1}M(z)s_w}{p}
       -\frac{(M(z)s_w)^T S M(z)s_w}{4p}.
\end{align*}
\end{proposition}
\begin{proof}
Fix $z\ne0$ and write $a=M(z)w$, $b=M(z)s_w$. Let $\mathscr T_u$ denote $U(u)^{-1}$ followed by Fourier transformation in $w$.

At the seed the kernel of $\mathscr T_0$ is $e^{ia^Tb/p}$ since $a^Tb=pw^Ts_w$. Fourier transformation of \eqref{eq:amplitude-evolution} takes $|w|^2$ to $-p\Delta_b$ and $M(z)\nabla_w$ to $-ib$. For the kernel of $\mathscr T_u$ in the form $d(u)e^{iW(u,b)/p}$ we therefore require
\[
 W_u=|\nabla_b W|^2+\tfrac14 b^T\K b,\qquad
 d'/d=\Delta_b W,\qquad W(0,b)=a^Tb,\quad d(0)=1.
\]

The characteristics are just our Jacobi fields. Indeed along $b'=-2\nabla_bW$ we have $(\nabla_bW)'=\K b/2$, so $b''=-\K b$ and
\[\frac{dW}{du}=\tfrac14(b^T\K b-|b'|^2)=-\tfrac14(b^Tb')'.\]
Thus we only need the end values of $b^Tb'$. With $b(0)=c$, $b'(0)=-2a$, Proposition~\ref{prop:rosen} gives
\[b=E(c-2Ha),\qquad b'=Sb-2E^{-T}a .\]
Solving for $c$ and integrating along the characteristic gives
\[W=\tfrac12 a^Tc-\tfrac14 b^Tb'
   =a^THa+a^TE^{-1}b-\tfrac14 b^TSb .
\]
In particular $\Delta_b W=-\tfrac12\tr S$, so $d=(\det E)^{-1/2}$ with the positive square root fixed at the seed.

We now superpose the modes with the weight $e^{i(pv+y^TQ)}A_G(z,w)\,d^2w$. The integral is Schwartz in $b$, being an ordinary Fourier transform followed by an invertible linear substitution and multiplication by a quadratic phase. It has the prescribed initial value and is unique by conservation of the $L^2$ norm. The remaining Fourier integral in $z$ gives \eqref{eq:explicit-phase}. In flat space the characteristics are $b=c-2ua$ and $W/p=w^Ts_w+u|w|^2$.
\end{proof}

\section{The covariant master equation}\label{sec:master}

Let $(e_1,e_2)^T=E^{-T}\partial_y$ be the orthonormal screen frame. Choose a spin dyad with $o_{A'}\iota^{A'}=1$. We lower and raise indices by $\xi_{A'}=\xi^{B'}\epsilon_{B'A'}$ and $\xi^{A'}=\epsilon^{A'B'}\xi_{B'}$, and similarly for the conjugate spinors. With spinor indices in the order $AA'$ put
\[
 \bar o o=\ell=\partial_v,\qquad
 \bar\iota\iota=n=\partial_u,\qquad
 \bar o\iota=m=(e_1- i e_2)/\sqrt2 .
\]
Write $s^{A'}=\zeta o^{A'}+\eta\iota^{A'}$, where $s_z,s_w$ are the real columns of $\zeta,\eta$. Thus the pairing in \eqref{eq:field-FT} is
\[z^Ts_z+w^Ts_w
  =\tfrac12(\bar z\zeta+\bar w\eta+z\bar\zeta+w\bar\eta).
\]

\begin{lemma}\label{lem:spectral-spinor}
Let $\A=U\A_0U^{-1}$, where $U$ belongs to the Jacobi group. The two observables
\[
 U(i\partial_{\bar z})U^{-1},\qquad
 U(i\partial_{\bar w})U^{-1}
\]
span a complex vector space depending only on $\A$. In this basis the joint eigenvalues of the functional $L_sU^{-1}$ are $\zeta/2$ and $\eta/2$, respectively.

In the chosen spin dyad a tangent vector $X$ determines the Hermitian form
\[X^v|z|^2+(EX^y)^TQ+X^u|w|^2\]
on the Fourier variables $(z,w)$. Twice its determinant is $g(X,X)$.
\end{lemma}
\begin{proof}
The freedom in the choice of $U$ is right multiplication by an element of the stabilizer of $\A_0$. By Lemma~\ref{lem:retraction} and Propositions~\ref{prop:heis-stab} and~\ref{prop:seed-normalizer}, the stabilizer is generated, up to sign, by $e^{itN_0}$ and the changes of variables
\[
 (z,w)\longmapsto(z,az+bw),\qquad
 a,b\in\C,\quad b\ne0.
\]
Here $a$ comes from the Heisenberg stabilizer, and $b$ from the rotation and dilation of the $w$-plane. These changes of variables are complex linear, so by the chain rule they preserve the span of $\partial_{\bar z}$ and $\partial_{\bar w}$. Also $N_0=-\Delta_w/4$ commutes with both derivatives.

Integration by parts in the Fourier integral at the seed gives
\[
 L_s(i\partial_{\bar z}f)=\frac{\zeta}{2}L_s(f),\qquad
 L_s(i\partial_{\bar w}f)=\frac{\eta}{2}L_s(f).
\]
Replacing $f$ by $U^{-1}f$ gives the eigenvalue equations at $\A$.

Write $a=EX^y$. In the chosen dyad
\[
 (X^{AA'})_{A,A'}=
 \begin{pmatrix}
 X^v&(a_1+ i a_2)/\sqrt2\\
 (a_1- i a_2)/\sqrt2&X^u
 \end{pmatrix}.
\]
Contracting with $(z,w)$ and $(\bar z,\bar w)$ gives the indicated form, since $Q_1+ i Q_2=\sqrt2\,\bar z w$. Twice the determinant is $2X^uX^v-|EX^y|^2=g(X,X)$.
\end{proof}

Let $\partial_{A'}=\partial/\partial s^{A'}$ denote the vertical derivative with respect to the spinor argument. If $\theta$ is the pullback of the solder form and $Ds^{B'}$ the covariant differential of the tautological spinor, the definition by duality is
\[
 \theta^{BB'}(\partial_{A'})=0,\qquad
 Ds^{B'}(\partial_{A'})=\delta_{A'}{}^{B'},\qquad
 D\bar s^B(\partial_{A'})=0 .
\]
The horizontal derivative $\nabla_X$ differentiates along a curve with the spinor argument carried parallel. Put
\begin{align}
 N&=(o_{A'}s^{A'})o^{B'}\partial_{B'}=\eta\partial_\zeta,
 &\quad \kappa&=\tfrac12(\K_{11}-\K_{22})+ i\K_{12},\notag\\
 \CK&=\bar\kappa N^2+(\tr\K)N\bar N+\kappa\bar N^2 .
 \label{eq:CK}
\end{align}
We continue to work with $A_G\in\mathscr D$. In particular the data are supported away from $p=0$. On the Fourier amplitude $\partial_v^{-1}$ is multiplication by $1/( i p)$.

\subsection{Differentiating the transported amplitude}

\begin{lemma}\label{lem:amplitude-differentials}
For the transported amplitude \eqref{eq:Xi} in any regular Rosen chart, using its normalized moving frame, we have
\[
 \partial_v\Xi= i p\Xi,\qquad
 \partial_u\Xi= i\Ham\Xi,\qquad
 \partial_y\Xi= i(E^TQ-E'^TY)\Xi .
\]
\end{lemma}
\begin{proof}
The first two identities follow by differentiation. In the third, differentiation gives $\partial_y\Xi= i(U^{-1}QU)\Xi$. We can read off this conjugate directly from Proposition~\ref{prop:rosen}. Indeed,
\[
 E^T\widehat Q-E'^T\widehat Y
 =(E^TE'-E'^TE)(Y+HQ)+E^TEH'Q=Q .
\]
Conjugating by $U^{-1}$ gives the required formula. In particular this argument does not require $U(0)=I$.

Equivalently, $(U^{-1}QU)'= i[\Ham,U^{-1}QU]$. Since $[Y^T\K Y,Q]=-2 i C\K Y$ and $[Q^TQ,Y]=2 i CQ$, we have $ i[\Ham,Q]=\K Y$ and $ i[\Ham,Y]=-Q$. Substituting $LQ+PY$ gives $L'=-P$, $P'=L\K$, just the Jacobi equation for $L=E^T$.
\end{proof}

\subsection{Spin connection}

\begin{lemma}\label{lem:connection}
The spin connection is
\begin{equation}\label{eq:spin-connection}
 \nabla o=0,\qquad \nabla\iota=\gamma o,\qquad
 \gamma=\frac{(E' d y)_1- i(E' d y)_2}{\sqrt2}.
\end{equation}
In particular $\ell_{AA'}=\bar o_Ao_{A'}$ represents $d u$. Along a curve with parallel spinor argument, $\dot\eta=0$ and $\dot\zeta=-\gamma(\dot x)\eta$.
\end{lemma}
\begin{proof}
In Rosen coordinates the only nonzero Christoffel symbols, apart from symmetry of the lower indices, are
\[
 \Gamma^v_{ij}=\tfrac12 h'_{ij},\qquad
 \Gamma^i_{uj}=\tfrac12(h^{-1}h')^i{}_j .
\]
These follow at once from $g_{ij}=-h_{ij}$ and $g_{uv}=1$. Using $h'=2E^TSE$ and $(E^{-1})'=-E^{-1}S$ gives
\[
 \nabla_{e_j}n=S_{ij}e_i,\qquad
 \nabla_{e_j}e_i=S_{ij}\ell,\qquad
 \nabla\ell=0,\qquad \nabla_n e_i=\nabla_\ell e_i=0 .
\]
In particular $\nabla m=\gamma\ell$ and $\nabla n=\bar\gamma m+\gamma\bar m$. These are just the equations induced by \eqref{eq:spin-connection}, which preserves the alternating spinor. Hence it is the spin lift of the metric connection. Lowering the index of $\partial_v$ gives $d u$. Finally, differentiate $\zeta o+\eta\iota$ along the curve and equate its two coefficients to zero.
\end{proof}

\begin{corollary}\label{cor:curvature}
With $\mathcal R(X,Y)=[\nabla_X,\nabla_Y]-\nabla_{[X,Y]}$, the curvature coefficients in \eqref{eq:CK} are given by
\[
 \mathcal R(n,m)\iota=-\bar\kappa o,\qquad
 \mathcal R(n,\bar m)\iota=-\tfrac12(\tr\K)o .
\]
Also $\operatorname{Ric}=(\tr\K)\, d u^2$.
\end{corollary}
\begin{proof}
By \eqref{eq:spin-connection}, $\mathcal R(X,Y)\iota= d\gamma(X,Y)o$. Since $E''=-\K E$,
\[
  d\gamma(n,e_j)=
 \frac{(E''E^{-1})_{1j}- i(E''E^{-1})_{2j}}{\sqrt2}
 =-\frac{\K_{1j}- i\K_{2j}}{\sqrt2}.
\]
Take the two indicated complex combinations, using $\K_{12}=\K_{21}$. For the Ricci tensor put $T=\tfrac12 h^{-1}h'=E^{-1}E'$. The Christoffel symbols in Lemma~\ref{lem:connection} give only $\operatorname{Ric}_{uu}=-\tr(T'+T^2)=-\tr(E^{-1}E'')=\tr\K$.
\end{proof}

In the following, we denote by $\longleftrightarrow$ a correspondence in which the expression on the left acts on the field and the one on the right acts on the amplitude under the Fourier integral \eqref{eq:field-FT}. Put
\[
 B_1=s_{w,1}\partial_{s_{z,1}}+s_{w,2}\partial_{s_{z,2}},\qquad
 B_2=s_{w,2}\partial_{s_{z,1}}-s_{w,1}\partial_{s_{z,2}} .
\]

\begin{lemma}\label{lem:screen}
Parallel transport of the spinor argument gives $\nabla_y=\partial_y-E'^TB/\sqrt2$ on the field. In the screen frame we have
\[\nabla_{e_j}\Psi_G\longleftrightarrow i Q_j\Xi .\]
\end{lemma}
\begin{proof}
The equations for $\dot\zeta,\dot\eta$ give the horizontal derivative $\partial_y-\gamma(\partial_y)N- \bar\gamma(\partial_y)\bar N$. Now $B_1=N+\bar N$ and $B_2=- i(N-\bar N)$, giving the first assertion. Under Fourier integration $\partial_{s_{z,k}}$ inserts $ i z_k$, whereas multiplication by $s_{w,j}$ gives $ i\partial_{w_j}$ on the amplitude by integration by parts. Thus
\[
 s_{w,j}\partial_{s_{z,k}}\longleftrightarrow-z_k\partial_{w_j},
 \qquad B\longleftrightarrow-M(z)\nabla_w=- i\sqrt2\,Y .
\]
Using Lemma~\ref{lem:amplitude-differentials} we get
\[
 \nabla_y\Psi_G\ \longleftrightarrow\
 \underbrace{ i(E^T Q-E'^T Y)\Xi}_{\partial_y}
   +\underbrace{ i E'^T Y\Xi}_{\text{spin connection}}
 = i E^T Q\Xi .
\]
In the screen frame $e=E^{-T}\partial_y$, this gives $ i Q_j\Xi$.
\end{proof}

\subsection{Mixed fibre derivative}

Write $X=X^v\partial_v+X^y\cdot\partial_y+X^u\partial_u$.

\begin{lemma}\label{lem:mixed}
On $e^{ i(z^T s_z+w^T s_w)}$ the terms of the mixed fibre derivative have the indicated multipliers.
\[
 4X^{AA'}\bar\partial_A\partial_{A'}
 = X^v\,\underbrace{\Delta_{s_z}}_{{-p}}
   +(EX^y)^T
    \underbrace{\sqrt2\,M\bigl(\overbrace{\nabla_{s_z}}^{{ i z}}\bigr)
                         \overbrace{\nabla_{s_w}}^{{ i w}}}%
               _{{-\sqrt2\,M(z)w=-Q}}
   +X^u\,\underbrace{\Delta_{s_w}}_{{-|w|^2}} .
\]
Moreover $\CK=\tfrac12 B^T\K B\longleftrightarrow-Y^T\K Y$.
\end{lemma}
\begin{proof}
For $X=\ell,n$ the operators are respectively $4\partial_{\bar\zeta}\partial_\zeta=\Delta_{s_z}$ and $4\partial_{\bar\eta}\partial_\eta=\Delta_{s_w}$. For $X=m=\bar o\iota$ we have
\[
 4\partial_{\bar\zeta}\partial_\eta
 =(\partial_{s_{z,1}}+ i\partial_{s_{z,2}})
   (\partial_{s_{w,1}}- i\partial_{s_{w,2}})
 \longleftrightarrow -z\bar w .
\]
The conjugate operator inserts $-\bar z w$. Taking the two real combinations for $e_1,e_2$ gives exactly $\sqrt2 M(\nabla_{s_z})\nabla_{s_w}$, with multiplier $-Q$. The screen components of $X$ are $EX^y$, which proves the formula.

Finally, expand $B^T\K B/2$ using $B_1=N+\bar N$ and $B_2=- i(N-\bar N)$. The coefficients of $N^2,N\bar N,\bar N^2$ are $\bar\kappa,\tr\K,\kappa$, respectively. The multiplier calculation for $B$ in Lemma~\ref{lem:screen} gives the assertion about $\CK$.
\end{proof}

\subsection{The master equation}

\begin{theorem}\label{thm:master}
For $A_G\in\mathscr D$ the helicity-generating field \eqref{eq:field-FT} on a regular Rosen chart satisfies
\begin{equation}\label{eq:field-master}
 \nabla_{AA'}\Psi_G+4 i\bar\partial_A\partial_{A'}\Psi_G
   =\tfrac12\ell_{AA'}\partial_v^{-1}\CK\Psi_G .
\end{equation}
For arbitrary Hilbert space data this holds weakly away from zero $v$-frequency.
\end{theorem}
\begin{proof}
Along $\partial_v$ and $\partial_u$ the dyad is parallel. Thus we can read off these two derivatives from Lemma~\ref{lem:amplitude-differentials}, using $Q^TQ/(2p)=|w|^2$ in \eqref{eq:Ham}. For the screen derivatives use Lemma~\ref{lem:screen}, and for the two remaining columns use Lemma~\ref{lem:mixed}. Every entry in the table acts on the same Fourier amplitude $\Xi$.
\begin{center}
 \small\renewcommand{\arraystretch}{1.18}
 \begin{tabular*}{0.96\linewidth}{@{\extracolsep{\fill}}lccc@{}}
 \toprule
 & \textbf{Spacetime} & \textbf{Mixed fibre} & \textbf{Source}\\
 $X$ & $\nabla_X$ & $4 i X^{AA'}\bar\partial_A\partial_{A'}$
      & $\tfrac12 d u(X)\partial_v^{-1}\CK$ \\
 \midrule
 $\partial_v$ & $ i p$ & $- i p$ & $0$\\
 $e_1$ & $ i Q_1$ & $- i Q_1$ & $0$\\
 $e_2$ & $ i Q_2$ & $- i Q_2$ & $0$\\
 $\partial_u$ & $ i|w|^2+\dfrac{ i}{2p}Y^T\K Y$
      & $- i|w|^2$ & $\dfrac{ i}{2p}Y^T\K Y$\\
 \bottomrule
 \end{tabular*}
\end{center}
In each row the sum of the first two entries after $X$ is the last entry. In particular the sign in the last row comes from $-1/(2 i p)= i/(2p)$.

In the notation of the introduction, $\psi_f(x,\lambda)=\Psi_G(x,2\lambda)$ for $f=\pi^2 A_G$. The two fibre derivatives each acquire a factor of two, whereas $N$ and $\bar N$ are unchanged. Thus we obtain \eqref{eq:master}.

Finally, take $A_{G_j}\in\mathscr D$ converging to $A_G$ in $L^2$. By unitarity of the transport and Plancherel,
\[
 \|\Psi_{G_j}(x,\cdot)-\Psi_G(x,\cdot)\|_{L^2( d^4s)}
       =(2\pi)^2\|A_{G_j}-A_G\|_2
\]
uniformly in $x$. Before passing to the limit apply $\partial_v$ to \eqref{eq:field-master} for $G_j$. The resulting equation
\[
 \partial_v\bigl(\nabla_{AA'}+4i\bar\partial_A\partial_{A'}\bigr)\Psi_{G_j}
     =\tfrac12\ell_{AA'}\CK\Psi_{G_j}
\]
involves only differential operators. The estimate gives convergence in distributions, locally in $(u,y)$ and tempered in $(v,s)$. Thus the differentiated equation holds for $G$ at all frequencies. As its coefficients are independent of $v$, we can Fourier transform in $v$ and divide by $i\nu$ wherever the dual variable $\nu$ is nonzero.
\end{proof}
\section{Field equations}\label{sec:field-equations}

We have derived the master equation for helicity-generating fields. What equations do the individual helicities satisfy? For spin greater than one, the zero rest-mass equation is subject to the Buchdahl compatibility condition~\cite{Buchdahl}. We shall see how the same contraction occurs in the source term of the divergence equation.

As before, take $A_G\in\mathscr D$. Write
\[
 \Phi^{(m,n)}_{A_1\ldots A_m A'_1\ldots A'_n}
 =\left.\bar\partial_{A_1}\cdots\bar\partial_{A_m}
          \partial_{A'_1}\cdots\partial_{A'_n}\Psi_G\right|_{s=0},
 \qquad \phi^{(n)}=\Phi^{(0,n)} .
\]
Thus our coefficients are the derivatives themselves, with no factorials. We first consider the scalar and then the pure primed coefficients.

\subsection{Scalar fields}

Set $\phi(x)=\Psi_G(x,0)$. At $s=0$ the $u$-dependent factor in \eqref{eq:explicit-phase} is $(\det h)^{-1/4}\exp(iQ^THQ/(2p))$. With $(\gamma,\xi)=(p,Q)/(2\pi)$ and $H(0)=0$ this is the scalar Fourier multiplier of~\cite[Theorem~1]{HSPW5}.

\begin{proposition}\label{prop:scalar-field}
We have
\[
 \nabla_{AA'}\phi=-4 i\,\Phi^{(1,1)}_{AA'},\qquad
 \nabla^{AA'}\Phi^{(1,1)}_{AA'}=0 .
\]
In particular $\Box_g\phi=\nabla^{AA'}\nabla_{AA'}\phi=0$.
\end{proposition}
\begin{proof}
At the zero spinor the curvature term vanishes, giving the first equation. Taking a fibre coefficient commutes with covariant differentiation, since the spinor argument is carried parallel. On a bilinear polynomial only $N\bar N$ can contribute to $\CK$. Its output is proportional to $\eta\bar\eta$. Thus the $(1,1)$ coefficient of \eqref{eq:field-master} gives
\[
 \nabla_{AA'}\Phi^{(1,1)}_{BB'}
    +4 i\,\Phi^{(2,2)}_{AB A'B'}
 =\tfrac12(\tr\K)\ell_{AA'}\ell_{BB'}\,
       \partial_v^{-1}\bigl(\ell^{CC'}\Phi^{(1,1)}_{CC'}\bigr).
\]
Contract with $\epsilon^{AB}\epsilon^{A'B'}$. The $(2,2)$ coefficient drops out by symmetry and $\ell^{AA'}\ell_{AA'}=0$. This gives the second equation. Now take the divergence of the first.
\end{proof}

\subsection{A polynomial model for higher spin}

Evaluate the field of helicity $n/2$ on $n$ copies of a spinor $t^{A'}$. Put
\[
 f_n(t)=\phi^{(n)}(t,\ldots,t),\qquad
 L(t)=o_{A'}t^{A'},\qquad D=o^{A'}\frac{\partial}{\partial t^{A'}} .
\]
On these polynomials $N=LD$ and $D(L)=0$. Write $j_n^A(t)$ for the divergence evaluated on $n-1$ copies of $t$, i.e.,
\[
 j_n^A(t)=\bigl(\nabla^{AA'}\phi^{(n)}_{A'B'_1\ldots B'_{n-1}}\bigr)
             t^{B'_1}\cdots t^{B'_{n-1}} .
\]

\begin{proposition}\label{prop:helicity-divergence}
For $n\ge1$ we have
\begin{equation}\label{eq:helicity-divergence}
 j_n^A(t)=\frac{\bar\kappa}{2n}\,\bar o^A\partial_v^{-1}
                    \bigl[L(t)^2D^3f_n(t)\bigr].
\end{equation}
For the pure unprimed coefficients we interchange primed and unprimed indices and replace $\bar\kappa$ by $\kappa$.
\end{proposition}
\begin{proof}
The helicity convention of Proposition~\ref{prop:flat-field} still applies, since $C,Q,Y$ are invariant under a common phase change of $z,w$, and hence so is the transport.

Take $n$ primed fibre derivatives of \eqref{eq:field-master} at $s=0$ and contract the primed derivative index of $\nabla$ with one of the field indices. The next mixed coefficient drops out, since two of its $n+1$ symmetric primed indices are contracted with the alternating spinor.

Now $\CK$ preserves both degrees. Only $\bar\kappa N^2$ acts on the pure primed polynomial. The factor $\ell^{AA'}=\bar o^Ao^{A'}$ inserts $o$ into one of the $n$ slots, whereas $D$ inserts it in turn into all $n$ slots. Thus we have to apply $D/n$ to $N^2 f_n$. But
\[D N^2f_n=D(LD)^2f_n=L^2D^3f_n,\]
since $o_{A'}o^{A'}=0$. This proves \eqref{eq:helicity-divergence}. Taking barred fibre derivatives instead leaves just $\kappa\bar N^2$ in the curvature term.
\end{proof}

\subsection{Weyl and Maxwell equations}

\begin{corollary}\label{cor:weyl-maxwell}
The fields of helicities $\tfrac12$ and $1$ satisfy the Weyl and source-free Maxwell equations, respectively,
\[
 \nabla^{AA'}\phi^{(1)}_{A'}=0,\qquad
 \nabla^{AA'}\phi^{(2)}_{A'B'}=0 .
\]
\end{corollary}
\begin{proof}
For $n=1$ the polynomial is linear, so $N^2f_1=0$. For $n=2$ the curvature operator can act on $f_2(t)=\phi^{(2)}(t,t)$. Indeed
\[
 N^2 f_2=2L^2\phi^{(2)}(o,o),\qquad
 \tfrac12 D(N^2 f_2)=0 .
\]
The factor of two accounts for the two ways of inserting $o$ in the two slots. Inserting it once more gives zero, since $D(L)=0$. In either case the divergence vanishes.
\end{proof}

\subsection{Buchdahl compatibility}

\begin{proposition}\label{prop:curvature-source}
For $n\ge3$, with $t$ parallel along $\ell=\partial_v$, we have
\begin{equation}\label{eq:propagated-source}
 \nabla_\ell j_n^A(t)=
 \binom{n-1}{2}\bar\kappa\,\bar o^A L(t)^2\,
       \phi^{(n)}(o,o,o,t,\ldots,t).
\end{equation}
In particular, at spin $\tfrac32$,
\[
 \nabla_\ell\!\left(\nabla^{AB'}\phi^{(3)}_{B'C'D'}\right)
 =\bar\kappa\bar o^A o_{C'}o_{D'}\,
    \phi^{(3)}_{E'F'G'}o^{E'}o^{F'}o^{G'} .
\]
\end{proposition}
\begin{proof}
The dyad is parallel along $\ell$ and $\bar\kappa$ is independent of $v$. Thus differentiating \eqref{eq:helicity-divergence} along $\ell$ cancels $\partial_v^{-1}$. Now
\[D^3 f_n(t)=n(n-1)(n-2)\phi^{(n)}(o,o,o,t,\ldots,t).\]
Dividing by $2n$ gives the binomial coefficient. For $n=3$ it is one, and there are no remaining slots in the triple contraction.
\end{proof}

On a vacuum plane wave the spinor form of the Buchdahl condition~\cite[equations~(2.2)--(2.3)]{Araneda} reduces to the following.
\begin{corollary}\label{cor:buchdahl}
On a vacuum plane wave, wherever the Weyl curvature is nonzero, a symmetric primed spinor $\chi$ of rank $n\ge3$ satisfying the source-free equation $\nabla^{AA'}\chi_{A'B'_1\ldots B'_{n-1}}=0$ must satisfy
\[\chi(o,o,o,t,\ldots,t)=0\qquad\text{for all }t .\]

\end{corollary}
\begin{proof}
By Corollary~\ref{cor:curvature}, $\tr\K=0$ in vacuum and the curvature acts on a primed covector by
\[
 \mathcal R_{AP'BQ'}\xi_{F'}
   =-\bar\kappa\epsilon_{AB}o_{P'}o_{Q'}o_{F'}o^{G'}\xi_{G'} .
\]
Thus the primed Weyl spinor is proportional to $o_{A'}o_{B'}o_{C'}o_{D'}$.

Now apply $\nabla_A{}^{C'}$ to $\nabla^{AB'}\chi_{B'C'D'_1\ldots D'_{n-2}}=0$. By skew-symmetry, the partially contracted gradient becomes a partially contracted curvature operator. Since the curvature operator is proportional to Weyl, it inserts three $o$ into the contraction, and leaves one $o$ with a free index. Evaluating the $n-2$ remaining slots on $t$ gives
\[(n-2)\bar\kappa\,L(t)\,\chi(o,o,o,t,\ldots,t)=0 .\]
The polynomial $L$ is nonzero, which implies the result.
\end{proof}

The right hand side of \eqref{eq:propagated-source} picks out this same contraction. On a Fourier mode $e^{ i pv}$, $p\ne0$, $\partial_v^{-1}$ in \eqref{eq:helicity-divergence} is simply $1/( i p)$. It is in this sense that at higher helicity \emph{the Weyl curvature acts as a potential for the propagating field.}

\subsection{Conformal equivariance}\label{sec:conformal-equivariance}

Reparametrizations of the central null geodesic enter the classification of conformal isometries of conformally curved plane waves~\cite[Theorems~12 and~13]{HSPW2}. In the proof of Theorem~\ref{thm:converse} we saw that a change of parameter along the central null geodesic leaves the point algebras unchanged. We now determine its effect on the transport of their joint generalized eigenstates.

Let $u=f(t)$, with $f'>0$, and put $F(t,v,y)=(f(t),v,y)$. Write
\[
 r=\sqrt{f'},\qquad \sigma=\frac{r'}r,\qquad
 \{f,t\}=\frac{f'''}{f'}-\frac32\left(\frac{f''}{f'}\right)^2
        =2(\sigma'-\sigma^2).
\]
Here $\{f,t\}$ is the Schwarzian derivative of $f$. As before, take $\widetilde H=H\circ f$ and $\widetilde E=r^{-1}E\circ f$.

\begin{proposition}\label{prop:conformal-transport}
The metric and the matrix of the Jacobi equation become
\begin{equation}\label{eq:conformal-profile}
 \widetilde g=r^{-2}F^*g,\qquad
 \widetilde{\K}=(f')^2\K\circ f+\tfrac12\{f,t\}I .
\end{equation}
This accounts locally for all changes of conformal scale preserving the parallel null line spanned by $\ell$. With corresponding choices of the metaplectic lifts, the field $\widetilde\Psi_G$ is $T_f\Psi_G$, where
\begin{equation}\label{eq:conformal-transport}
 (T_f\Psi)(t,v,y;\zeta,\eta)
 =r\,e^{ i\sigma|\eta|^2/4}\,
       \Psi(f(t),v,y;\zeta,r\eta).
\end{equation}
The phase comes from the derived algebra of the quadratic normalizer. At each point the transformation on the spinor fibre is unitary. For $A_G\in\mathscr D$, the component $\phi_{jk}$ of $\phi^{(j+k)}$ obtained by inserting $j$ copies of $o$ and $k$ copies of $\iota$ transforms by $\widetilde\phi_{jk}=r^{k+1}\phi_{jk}\circ F$.
\end{proposition}
\begin{proof}
The first formula follows at once from $h=E^TE$. Now
\[
 \widetilde E'=rE'\circ f-\sigma\widetilde E,\qquad
 \widetilde E''=r^3E''\circ f-(\sigma'-\sigma^2)\widetilde E,
\]
giving the second formula by the Jacobi equation.

Suppose the line of $\ell$ is parallel for $g_1=e^{2\omega}g$. Pair the change of connection with an arbitrary $Z\perp\ell$. Since $\nabla\ell=0$ we obtain
\[0=g(\nabla^1_X\ell,Z)=\ell(\omega)g(X,Z)-du(X)Z(\omega).\]
First take $X=Z=e_1$, giving $\ell(\omega)=0$. Then $X=n$ gives $Z(\omega)=0$ for every $Z$ tangent to a wavefront. Hence locally $\omega=\omega(u)$. For such a scale $\ell$ itself remains parallel, and $dt=e^{2\omega}du$ gives the required reparametrization.

Since $\widehat Y=E(Y+HQ)$ and $\widehat Q=\widehat Y'$, we have
\[
 \widetilde{\widehat Y}=r^{-1}\widehat Y\circ f,\qquad
 \widetilde{\widehat Q}=r\widehat Q\circ f
                       -\sigma r^{-1}\widehat Y\circ f .
\]
These are just the scale and shear of Corollary~\ref{cor:actions}. Thus we may take
\[
 \widetilde U(t)=U(f(t))\,
    e^{ i(\log r)L_{\mathrm{scale}}}e^{- i\sigma N_0}.
\]
Both factors on the right of $U(f(t))$ fix the seed algebra. The displacement $D(v,y)$ is unchanged. Thus in evaluating the field at the seed we have to apply the inverse scale followed by the inverse shear. The inverse scale sends an amplitude $A(z,w)$ to $r^{-1}A(z,w/r)$. Fourier transformation in the two real coordinates of $w$ therefore gives the factor $r$ and replaces $\eta$ by $r\eta$. Now by Proposition~\ref{prop:derived} the derived algebra is spanned by $N_0=-\Delta_w/4$. Its eigenvalue at the seed is $|\eta|^2/4$. Thus the inverse shear $e^{ i\sigma N_0}$ gives the phase in~\eqref{eq:conformal-transport}.

The Jacobian of $\eta\mapsto r\eta$ is $r^2$, giving unitarity. Now $\phi_{jk}=\left.\partial_\zeta^j\partial_\eta^k\Psi_G\right|_{s=0}$. The phase drops out, since every nonconstant term contains both $\eta$ and $\bar\eta$. Each $\eta$ derivative contributes a factor~$r$.
\end{proof}

It is convenient to separate off the Ricci curvature in the master equation. Put $\tau=\tr\K$, $\K^\circ=\K-\tfrac12\tau I$, and write $P_{ab}=\tfrac12(\operatorname{Ric}_{ab}-\tfrac16\operatorname{Scal}\,g_{ab})$ for the Schouten tensor. As before we work away from zero $v$-frequency.

\begin{lemma}\label{lem:schouten-master}
The master equation \eqref{eq:field-master} can equally well be written
\begin{equation}\label{eq:schouten-master}
 \nabla_{AA'}\Psi+4 i\bar\partial_A\partial_{A'}\Psi
 -\tfrac{ i}{4}P_{AA'BB'}\bar s^Bs^{B'}\Psi
 =\tfrac12\ell_{AA'}\partial_v^{-1}\mathcal C_{\K^\circ}\Psi .
\end{equation}
Writing $\mathcal D$ and $\mathcal L$ for the operators obtained by bringing everything to the left in \eqref{eq:field-master} and \eqref{eq:schouten-master}, respectively, we have
\begin{equation}\label{eq:schouten-difference}
 \mathcal D=\mathcal L+
 \tfrac{ i}{8}\tau|\eta|^2\, d u\,\partial_v^{-1}\mathcal D_v .
\end{equation}
\end{lemma}
\begin{proof}
By Corollary~\ref{cor:curvature}, $P=\tfrac12\tau\, d u^2$, since $d u$ is null. Thus $P_{AA'BB'}\bar s^Bs^{B'}=\tfrac12\tau\ell_{AA'}|\eta|^2$. On the other hand,
\[
 \CK-\mathcal C_{\K^\circ}
 =\tau N\bar N=\tfrac14\tau|\eta|^2\Delta_{s_z}.
\]
Now $\mathcal D_v=\mathcal L_v=\partial_v+ i\Delta_{s_z}$, so $\partial_v^{-1}\Delta_{s_z}= i(1-\partial_v^{-1}\mathcal D_v)$. We get \eqref{eq:schouten-difference} by substitution.
\end{proof}

On one-forms we also pull back the form index by $F$, so that $(T_f\alpha)_t=f'T_f(\alpha_u)$.

\begin{theorem}\label{thm:conformal-equivariance}
Under the change of parameter $u=f(t)$ we have
\begin{align}
 \widetilde{\mathcal L}T_f&=T_f\mathcal L,\label{eq:schouten-intertwining}\\
 \widetilde{\mathcal D}T_f&=T_f\mathcal D+
 \tfrac{ i}{8}\{f,t\}|\eta|^2\, d t\,\partial_v^{-1}T_f\mathcal D_v .
 \label{eq:master-intertwining}
\end{align}
In particular $T_f$ carries solutions of the master equation to solutions for the conformally related plane wave.
\end{theorem}
\begin{proof}
The $v$-component is immediate. For the screen components put $A=M(\nabla_{s_z})\nabla_{s_w}$. By Lemmas~\ref{lem:screen} and~\ref{lem:mixed},
\[
 \mathcal L_y=\partial_y-\tfrac1{\sqrt2}E'^TB
                         + i\sqrt2\,E^TA .
\]
Now $B=M(\nabla_{s_z})s_w$, so
\[
 BT_f=r^{-1}T_fB,\qquad
 AT_f=rT_fA+\tfrac{ i\sigma}{2}BT_f .
\]
The term from differentiating the phase cancels the term from $-\sigma\widetilde E$ in $\widetilde E'$. Thus $\widetilde{\mathcal L}_yT_f=T_f\mathcal L_y$.

It remains to check the $t$-component. We have
\[
 \mathcal L_u=\partial_u+i\Delta_{s_w}
 -\tfrac{i}{8}\tau|\eta|^2
 -\tfrac12\partial_v^{-1}\mathcal C_{\K^\circ}.
\]
Put $\theta=\sigma|\eta|^2/4$. Since $s_w$ has two real components,
\[
 \nabla_{s_w}\theta=\tfrac12\sigma s_w,\qquad
 \Delta_{s_w}\theta=\sigma,
\]
so that
\[
 e^{-i\theta}i\Delta_{s_w}e^{i\theta}
 =i\Delta_{s_w}-\sigma(1+s_w^T\nabla_{s_w})
              -\tfrac{i}{4}\sigma^2|\eta|^2.
\]
On differentiating \eqref{eq:conformal-transport} we therefore obtain
\begin{align*}
 \partial_tT_f-f'T_f\partial_u
 &=\sigma T_f(1+s_w^T\nabla_{s_w})
   +\tfrac{i}{4}\sigma'|\eta|^2T_f,\\
 i\Delta_{s_w}T_f-f'T_f i\Delta_{s_w}
 &=-\sigma T_f(1+s_w^T\nabla_{s_w})
   -\tfrac{i}{4}\sigma^2|\eta|^2T_f.
\end{align*}
The terms from differentiating $r$ and $r\eta$ in the first line are cancelled by the term in $\Delta_{s_w}\theta$ and the cross term in the second line, respectively. Adding, we get
\[
 (\partial_t+i\Delta_{s_w})T_f
 -f'T_f(\partial_u+i\Delta_{s_w})
 =\tfrac{i}{8}\{f,t\}|\eta|^2T_f.
\]

On the other hand, taking the trace in \eqref{eq:conformal-profile} gives
\[\widetilde\tau-(f')^2\tau\circ f=\{f,t\}.\]
Since $T_f(|\eta|^2\Psi)=f'|\eta|^2T_f\Psi$, we have
\[
 \widetilde\tau|\eta|^2T_f\Psi
 -f'T_f(\tau|\eta|^2\Psi)
 =\{f,t\}|\eta|^2T_f\Psi.
\]
Thus the Schwarzian term is cancelled by the Schouten tensor.

For the trace-free part of the curvature we have $\widetilde{\K}^\circ=(f')^2\K^\circ\circ f$. Using $BT_f=r^{-1}T_fB$ twice gives
\[
 \mathcal C_{\widetilde{\K}^\circ}T_f
 =\tfrac12 B^T\widetilde{\K}^\circ B T_f
 =(f')^2r^{-2}T_f\mathcal C_{\K^\circ}
 =f'T_f\mathcal C_{\K^\circ}.
\]
Since $T_f$ commutes with $\partial_v^{-1}$, this proves $\widetilde{\mathcal L}_tT_f=f'T_f\mathcal L_u$, completing the proof of \eqref{eq:schouten-intertwining}.

To return to the original master equation, apply \eqref{eq:schouten-difference} in the two scales. Since $\widetilde{\mathcal D}_vT_f=T_f\mathcal D_v$, we get
\begin{align*}
 \widetilde{\mathcal D}_tT_f-f'T_f\mathcal D_u
 &=\tfrac{i}{8}\bigl(\widetilde\tau-(f')^2\tau\circ f\bigr)
   |\eta|^2\partial_v^{-1}T_f\mathcal D_v\\
 &=\tfrac{i}{8}\{f,t\}|\eta|^2
   \partial_v^{-1}T_f\mathcal D_v,
\end{align*}
giving \eqref{eq:master-intertwining}. The same calculation applies to weak solutions, since $T_f$ commutes with cutoffs in $v$-frequency.
\end{proof}

\begin{corollary}\label{cor:projective-freedom}
A vacuum scale can always be chosen locally. The corresponding wavefront parameters $t=t(u)$, with $t'>0$, are the solutions of the Schwarzian equation
\[\{t,u\}=\tr\K(u).\]
If $u$ and $t$ are both vacuum parameters, then
\[
 u=f(t)=\frac{at+b}{ct+d},\qquad
 M=\begin{pmatrix}a&b\\c&d\end{pmatrix}\in\mathrm{SL}(2,\R).
\]
The action on the field is given by
\begin{equation}\label{eq:projective-field}
 (T_M\Psi)(t,v,y;\zeta,\eta)
 =\frac{e^{-ic|\eta|^2/(4(ct+d))}}{ct+d}
 \Psi\left(\frac{at+b}{ct+d},v,y;\zeta,\frac{\eta}{ct+d}\right).
\end{equation}
Here $\widetilde E=(ct+d)E\circ f$, $\widetilde{\K}=(ct+d)^{-4}\K\circ f$, and $\widetilde{\mathcal D}T_M=T_M\mathcal D$.
\end{corollary}
\begin{proof}
Take the trace in \eqref{eq:conformal-profile} and use the Schwarzian derivative of the inverse function to yield
\[\widetilde\tau=(f')^2(\tau-\{t,u\})\circ f.\]
Thus the vacuum condition is $\{t,u\}=\tau$.

This equation can be solved by taking a pair of solutions to the second order equation $y'' + \tfrac12\tau y =0$, and letting $t=y_1/y_0$. Conversely, given $t$, a pair of solutions is $y_0=(t')^{-1/2}$, $y_1=ty_0$.

Write the change of parameter in homogeneous coordinates as
\[
 \begin{pmatrix}f_M(t)\\1\end{pmatrix}
 =r_M(t)M\begin{pmatrix}t\\1\end{pmatrix},
 \qquad r_M(t)=\frac1{ct+d}.
\]
Then
\[\sigma_M=\frac{r_M'}{r_M}=-\frac{c}{ct+d},\]
so \eqref{eq:conformal-transport} takes the form \eqref{eq:projective-field}. 

One verifies that $T_NT_M=T_{MN}$ by a direct calculation.
% ClearAll[a, b, c, d, e, f, g, h, m, n, t, x, y, psi, op];

% m = {{a, b}, {c, d}};
% n = {{e, f}, {g, h}};

% op[p_, F_][t_, x_, y_] := 
%   With[{j = p[[2]] . {t, 1}}, 
%    Exp[-I  p[[2, 1]]  (x^2 + y^2)/(4  j)]/j*
%     F[Together[(p[[1]] . {t, 1})/j], Together[x/j], Together[y/j]]];

% lhs = op[n, op[m, psi]][t, x, y];
% rhs = op[m . n, psi][t, x, y];

% FullSimplify[lhs/rhs, Assumptions -> Det[m] == 1 && Det[n] == 1]

\end{proof}

\appendix
\section{The null geodesic at infinity}\label{sec:null-geodesic-at-infinity}
In Proposition~\ref{prop:fixed-rays} the wavefront $u=s$ was cut out by the null cone of the point $I_s$ at infinity. We now define the null geodesic at infinity $\gamma_\infty$ for a plane wave, using the conformal tractor connection. We will show that each wavefront of the spacetime is incident with a single point of the curve $\gamma_\infty$. Moreover, the affine coordinates belonging to the natural projective structure on $\gamma_\infty$ give affine parameters $u$ on the plane wave for all vacuum metrics in the conformal class, assuming that the Weyl curvature is not identically zero. These all hold for plane waves of dimension $n+2$, for $n>1$.

Let $M$ be a connected smooth Lorentzian plane wave of dimension $n+2$. We assume that the dilations of $M$ are complete vector fields. Thus if $u:M\to\mathcal U$ is the wavefront projection onto a real interval $\mathcal U$, then the fibres of $u$ are Euclidean spaces. Put $\ell=du$ and $k=g^{-1}(\ell)$. In Brinkmann coordinates, $k=\partial_v$ is parallel and null, and the metric is
\[
 g=2\,du\,dv+y^T\K(u)y\,du^2-dy^Tdy,\qquad
 y\in\R^n,\qquad \K^T=\K .
\]
In our curvature convention,
$g(\mathcal R(\partial_u,\partial_i)\partial_u,\partial_j)=\K_{ij}$, and all other curvature components vanish apart from the symmetries. Hence
\begin{equation}\label{eq:ngi-schouten}
 \operatorname{Ric}=(\tr\K)\,\ell\otimes\ell,\qquad
 P=\rho\,\ell\otimes\ell,\qquad \rho=\frac1n\tr\K ,
\end{equation}
where $P$ is the Schouten tensor. The Weyl tensor $W$ is $\K-\rho\Id$.

Write $\mathcal W$ for the standard tractor bundle, $m$ for its metric, and $D$ its normal conformal connection~\cite[Section~2.2]{CapGover}. In the splitting determined by $g$ a tractor is a triple $I=(\sigma,\mu_b,\tau)$, with
\[
 m(I,I)=2\sigma\tau+g^{ab}\mu_a\mu_b,\qquad
 D_a\begin{pmatrix}\sigma\\ \mu_b\\ \tau\end{pmatrix}
 =\begin{pmatrix}
 \nabla_a\sigma-\mu_a\\
 \nabla_a\mu_b+P_{ab}\sigma+g_{ab}\tau\\
 \nabla_a\tau-P_a{}^b\mu_b
 \end{pmatrix}.
\]
In each fibre, the projective null quadric of $m$ is a copy of compactified Minkowski space of dimension $n+2$. The point $p$ is represented in that quadric by the canonical line $[X_p]$ where $X=(0,0,1)$ in this splitting.

Put
\[
 A=(1,0,0),\qquad B=(0,\ell,0),\qquad
 \mathcal E=\Span_{\R}(A,B).
\]
Since $\ell$ is parallel and null, \eqref{eq:ngi-schouten} gives
\begin{equation}\label{eq:ngi-tractor}
 DA=\rho\,du\otimes B,\qquad DB=-du\otimes A .
\end{equation}
Thus $\mathcal E$ is parallel, as for any pure radiation metric with parallel rays~\cite[Lemma~1]{LeistnerNurowski}. In the present case \eqref{eq:ngi-tractor} also gives flatness on $\mathcal E$. Hence there is a two-dimensional space $E$ of parallel sections. The metric is null on $E$.

\begin{theorem}\label{thm:ngi}
  The projective line $\gamma_\infty=\mathbb PE$ is a null geodesic in the projective null quadric of each tractor fibre. We call it the {\em null geodesic at infinity}. If the Weyl curvature is not identically zero, then every parallel totally null subbundle of $\mathcal W$ is contained in $\mathcal E$. Thus the conformal structure determines $E$ uniquely. The unique point of $\gamma_\infty$ incident with $X_p$ is
  \[\beta(p) = \mathbb P(\mathcal E_p\cap X_p^\perp) = [B_p].\]
  The map $\beta:M\to\gamma_\infty$ factors as $\beta = \delta\circ u$, where $\delta:\mathcal U\to\gamma_\infty$ is a local diffeomorphism. The wavefronts are the connected components of the fibres of $\beta$.
\end{theorem}

\begin{proof}
  At a point $p$, the projective line $\mathbb P\mathcal E_p$ has an affine section $I=A_p+tB_p$, which is a straight line. (Another affine section covers the missing point.) Two distinct points of this quadric generate a null geodesic in the fibre in this way precisely when they span a totally null two-plane. Since $m(X,A)=1$ and $m(X,B)=0$, the only point of $\gamma_\infty$ that is incident with $X_p$ is $B_p$.

  By \eqref{eq:ngi-tractor}, we have
  \[d\beta_p(Z)\colon B_p\longmapsto -du_p(Z)A_p\pmod{\R B_p}.\]
  Thus $\ker d\beta_p=\ker du$. This proves the factorization assertion.

It remains to prove uniqueness. The curvature endomorphism $R=D^2$ has the property that it kills $B,A,X$, and sends $B^\perp$ to $B$, onto wherever the Weyl curvature is non-zero. (Since $\nabla \otimes P=\rho'\ell\otimes\ell\otimes\ell$, the Cotton tensor vanishes.) Thus, let $V$ be any parallel null two-plane bundle. Then
\[R(V) \subset V\cap \operatorname{span}(A,B,X)^\perp.\]
But the only null vectors in $\operatorname{span}(A,B,X)^\perp$ are multiples of $B$, and therefore $R(V)\subset\mathbb R B$. Since $V$ is maximal, $B\in V$ as well. Applying the connection, we have $A\in V$ as well. Therefore $V=\mathcal E$.

(Any parallel line $V$ can be extended to a parallel two-plane bundle $V+(\mathcal E\cap V^\perp)$, so this argument shows in that case that $V\subset\mathcal E$.)
\end{proof}
  
\subsection{Vacuum scales}
A change of plane wave scale is a conformal change $g\mapsto\Omega(u)^2g$, $\Omega>0$. We then have
\begin{corollary}\label{cor:ngi-vacuum}
Fix $I\in\gamma_\infty$ and let $T$ be the pullback by $\beta$ of an affine coordinate on $\gamma_\infty\setminus\{I\}$. On each connected component of $M\setminus\beta^{-1}(I)$ the Schwarzian derivative of $T$ and the corresponding vacuum metric are given by
\begin{equation}\label{eq:ngi-vacuum}
 \{T,u\}=\frac2n\tr\K,\qquad
 \widehat g=\left|\frac{dT}{du}\right|g .
\end{equation}
Up to a constant factor, $\widehat g$ is the unique conformal representative for which $dT$ is parallel. Every vacuum plane wave scale arises this way locally. On a connected open set on which $W$ is not identically zero, this accounts for every Ricci-flat metric in the conformal class.
\end{corollary}
\begin{proof}
We first describe the points of $\gamma_\infty$ explicitly. By \eqref{eq:ngi-tractor}, for a section $fA+hB$ to be parallel reduces to
\[df=h\,du,\qquad dh=-\rho f\,du .\]
Thus $E$ is the solution space of the ordinary differential equation
\begin{equation}\label{eq:ngi-ode}
 f''+\rho f=0,\qquad I_f=fA+f'B .
\end{equation}
The pairing $m(X_p,I_f)=f(u(p))$ is just evaluation at $u(p)$. Thus the point of $\gamma_\infty$ incident with the wavefront $u=s$ is the kernel of evaluation at $s$. Its generator with $f'(s)=1$ is given in vacuum by $f(u)=u-s$.

Where $f\ne0$, the section $X/f$ pairs to one with $I_f$. Its derivative satisfies
\[D_a(X/f)\equiv f^{-1}(0,g_{ab},0)\pmod{\R X}.\]
Since $X$ is null and orthogonal to $D_aX$, we have
\[
 (g_{I_f})_{ab}
 =m\bigl(D_a(X/f),D_b(X/f)\bigr)
 =\frac{m(D_aX,D_bX)}{m(X,I_f)^2}=f^{-2}g_{ab}.
\]
In four dimensions, under $\mathcal W_{\C}\simeq\bigwedge^2\mathcal T$, this is the infinity twistor formula of Section~\ref{sec:flat} with $DX$ in place of $dX$.

Take the pole $I=[I_{f_0}]$ of the affine coordinate and choose an independent solution $f_1$ so that $[I_{f_1}-tI_{f_0}]$ has coordinate $t$. Incidence gives $T=f_1/f_0$, and
\[
 T'=\frac{c}{f_0^2},\qquad c=f_0f_1'-f_0'f_1=\text{constant}\ne0,\qquad
 \{T,u\}=-2\frac{f_0''}{f_0}=2\rho .
\]
Thus $\delta$ induces on the central null geodesic the same projective structure as the curve of skies in~\cite[Theorem~7.1]{HSPW6}.

By \cite[Lemma~21 and its proof]{HSPW1}, $f_0^{-2}g$ is vacuum with affine parameter $T\sim\int f_0^{-2}du$, and conversely every vacuum plane wave scale is of this form. If $dT$ is also parallel for $e^{2\psi}\widehat g$, then
\[dT\otimes d\psi+d\psi\otimes dT=\widehat g^{-1}(dT,d\psi)\,\widehat g .\]
Taking the trace gives $\widehat g^{-1}(dT,d\psi)=0$, so $d\psi=0$.

Finally, suppose that $\hat g = \Omega^{-2}g$ is Ricci-flat on a connected open subset of $M$ where $W$ is not identically zero. The tractor
\[J = \left(\Omega, d\Omega, -\frac{g^{-1}(d\Omega,d\Omega)}{2\Omega}\right)\]
is null. The first component of $DJ$ is zero and the middle component is $\Omega\hat P = 0$. The last component vanishes also because $m(J,DJ)=0$. Thus $J$ is parallel. By Theorem~\ref{thm:ngi} its line lies in $\mathcal E$, so $J=I_\Omega$ with $\Omega$ a solution of \eqref{eq:ngi-ode}.
\end{proof}

\subsection{Four-dimensional case}
In four dimensions, the preceding results can be interpreted in terms of local twistor transport. Under the identification $\mathcal W_{\C}\simeq\bigwedge^2\mathcal T$, the tractor connection is induced by the local twistor connection on $\mathcal T$~\cite{FSlocal} (see also~\cite[Section~4]{ADM}). By Proposition~\ref{prop:flat-incidence}, two distinct points of $\gamma_\infty$ correspond to parallel totally null twistor planes meeting in a null line $L$. Thus $L$ is parallel, and since the sum of the two planes is $L^\perp$, we have
\[\mathcal E_{\C}=L\wedge L^\perp\simeq L\otimes V,\qquad V=L^\perp/L.\]

The connection on $V$ is flat. Indeed, let $F$ be any curvature endomorphism of the local twistor connection and $R$ its induced action on $\bigwedge^2\mathcal T$. Since $R$ is skew and kills $B$, its image lies in $B^\perp$. But $R(B^\perp)\subset\R B$, so $R^3=0$. The eigenvalues of $R$ are the pairwise sums of the four eigenvalues of $F$, so these too must all vanish. Thus $F$ is nilpotent and kills the invariant line $L$. Since both $L$ and $\mathcal E_{\C}$ are flat, so is $V$.

The null lines in $V$ correspond exactly to the totally null twistor planes containing $L$. They form a circle in $\mathbb PV$, since $V$ has signature $(1,1)$, and this circle is the null geodesic at infinity $\gamma_\infty$. If the Weyl curvature is non-zero somewhere, these account for all parallel totally null twistor planes by Theorem~\ref{thm:ngi}. Moreover, any parallel null twistor line $S$ determines a parallel totally null real tractor plane with complexification $S\wedge S^\perp$, hence the same circle and the same common line. Thus $S=L$.

Writing $\mathcal X_p$ for the twistor plane representing the tractor $[X_p]$, the mapping $\beta$ is just
\[\beta(p)=\mathcal X_p\cap L_p^\perp\pmod{L_p}.\]

\bibliographystyle{amsplain}
\bibliography{plane-waves}

@misc{HSPW1,
  author        = {Holland, Jonathan and Sparling, George},
  title         = {Sachs equations and plane waves, {I}: {Rosen} universes},
  year          = {2024},
  eprint        = {2402.07036},
  archivePrefix = {arXiv},
  primaryClass  = {gr-qc},
  doi           = {10.48550/arXiv.2402.07036},
  url           = {https://arxiv.org/abs/2402.07036},
  note          = {\href{https://arxiv.org/abs/2402.07036}{arXiv:2402.07036}}
}

@misc{HSPW2,
  author        = {Holland, Jonathan and Sparling, George},
  title         = {Sachs equations and plane waves {II}: Isometries and conformal isometries},
  year          = {2024},
  eprint        = {2405.12748},
  archivePrefix = {arXiv},
  primaryClass  = {math-ph},
  doi           = {10.48550/arXiv.2405.12748},
  url           = {https://arxiv.org/abs/2405.12748},
  note          = {\href{https://arxiv.org/abs/2405.12748}{arXiv:2405.12748}}
}

@misc{HSPW3,
  author        = {Holland, Jonathan and Sparling, George},
  title         = {Sachs equations and plane waves {III}: Microcosms},
  year          = {2024},
  eprint        = {2412.10990},
  archivePrefix = {arXiv},
  primaryClass  = {math-ph},
  doi           = {10.48550/arXiv.2412.10990},
  url           = {https://arxiv.org/abs/2412.10990},
  note          = {\href{https://arxiv.org/abs/2412.10990}{arXiv:2412.10990}}
}

@misc{HSPW4,
  author        = {Holland, Jonathan and Sparling, George},
  title         = {Sachs equations and plane waves {IV}: Projective differential geometry},
  year          = {2025},
  eprint        = {2503.12503},
  archivePrefix = {arXiv},
  primaryClass  = {gr-qc},
  doi           = {10.48550/arXiv.2503.12503},
  url           = {https://arxiv.org/abs/2503.12503},
  note          = {\href{https://arxiv.org/abs/2503.12503}{arXiv:2503.12503}}
}

@misc{HSPW5,
  author        = {Holland, Jonathan and Sparling, George},
  title         = {Sachs equations and plane waves, {V}: {Ward}, {Fourier}, and {Heisenberg} symmetry on plane waves},
  year          = {2026},
  eprint        = {2603.28206},
  archivePrefix = {arXiv},
  primaryClass  = {gr-qc},
  doi           = {10.48550/arXiv.2603.28206},
  url           = {https://arxiv.org/abs/2603.28206},
  note          = {\href{https://arxiv.org/abs/2603.28206}{arXiv:2603.28206}}
}

@misc{HSPW6,
  author        = {Holland, Jonathan and Sparling, George},
  title         = {Sachs equations and plane waves {VI}: {Penrose} limits},
  year          = {2026},
  eprint        = {2604.17524},
  archivePrefix = {arXiv},
  primaryClass  = {gr-qc},
  doi           = {10.48550/arXiv.2604.17524},
  url           = {https://arxiv.org/abs/2604.17524},
  note          = {\href{https://arxiv.org/abs/2604.17524}{arXiv:2604.17524}}
}

@unpublished{HSTwistorHeisenberg,
  author        = {Holland, Jonathan and Sparling, George},
  title         = {Heisenberg Incidence, {Fock} Realizations, and Helicity-Generating Fields},
  note          = {Manuscript},
  month         = jul,
  year          = {2026}
}

@book{Folland,
  author        = {Folland, Gerald B.},
  title         = {{Harmonic Analysis in Phase Space}},
  series        = {Annals of Mathematics Studies},
  volume        = {122},
  publisher     = {Princeton University Press},
  address       = {Princeton, NJ},
  year          = {1989},
  isbn          = {9780691085289},
  url           = {https://press.princeton.edu/books/paperback/9780691085289/harmonic-analysis-in-phase-space},
  note          = {\href{https://press.princeton.edu/books/paperback/9780691085289/harmonic-analysis-in-phase-space}{ISBN 978-0-691-08528-9}}
}

@article{PenroseTwistor,
  author        = {Penrose, Roger},
  title         = {Twistor algebra},
  journal       = {J. Math. Phys.},
  volume        = {8},
  year          = {1967},
  pages         = {345--366},
  doi           = {10.1063/1.1705200},
  note          = {\href{https://doi.org/10.1063/1.1705200}{doi:10.1063/1.1705200}}
}

@article{NatarioTod,
  author        = {Nat{\'a}rio, Jos{\'e} and Tod, Paul},
  title         = {Linking, {Legendrian} linking and causality},
  journal       = {Proc. London Math. Soc. (3)},
  volume        = {88},
  year          = {2004},
  pages         = {251--272},
  eprint        = {gr-qc/0210036},
  archivePrefix = {arXiv},
  doi           = {10.1112/S0024611503014424},
  note          = {\href{https://doi.org/10.1112/S0024611503014424}{doi:10.1112/S0024611503014424}}
}

@article{Vasiliev,
  author        = {Vasiliev, M. A.},
  title         = {On conformal, {$\mathrm{SL}(4,\mathbb{R})$} and {$\mathrm{Sp}(8,\mathbb{R})$} symmetries of {4d} massless fields},
  journal       = {Nucl. Phys. B},
  volume        = {793},
  year          = {2008},
  pages         = {469--526},
  eprint        = {0707.1085},
  archivePrefix = {arXiv},
  primaryClass  = {hep-th},
  doi           = {10.1016/j.nuclphysb.2007.10.017},
  note          = {\href{https://doi.org/10.1016/j.nuclphysb.2007.10.017}{doi:10.1016/j.nuclphysb.2007.10.017}}
}

@article{Buchdahl,
  author        = {Buchdahl, H. A.},
  title         = {On the compatibility of relativistic wave equations for particles of higher spin in the presence of a gravitational field},
  journal       = {Il Nuovo Cimento},
  volume        = {10},
  year          = {1958},
  pages         = {96--103},
  doi           = {10.1007/BF02859608},
  note          = {\href{https://doi.org/10.1007/BF02859608}{doi:10.1007/BF02859608}}
}

@article{Araneda,
  author        = {Araneda, Bernardo},
  title         = {Symmetry operators and decoupled equations for linear fields on black hole spacetimes},
  journal       = {Class. Quantum Grav.},
  volume        = {34},
  year          = {2017},
  pages         = {035002},
  eprint        = {1610.00736},
  archivePrefix = {arXiv},
  primaryClass  = {gr-qc},
  doi           = {10.1088/1361-6382/aa51ff},
  note          = {\href{https://doi.org/10.1088/1361-6382/aa51ff}{doi:10.1088/1361-6382/aa51ff}}
}

@article{CapGover,
  author        = {{\v C}ap, Andreas and Gover, A. Rod},
  title         = {Standard tractors and the conformal ambient metric construction},
  journal       = {Ann. Global Anal. Geom.},
  volume        = {24},
  year          = {2003},
  pages         = {231--259},
  eprint        = {math/0207016},
  archivePrefix = {arXiv},
  doi           = {10.1023/A:1024726607595},
  note          = {\href{https://doi.org/10.1023/A:1024726607595}{doi:10.1023/A:1024726607595}}
}

@article{LeistnerNurowski,
  author        = {Leistner, Thomas and Nurowski, Pawe{\l}},
  title         = {Conformal pure radiation with parallel rays},
  journal       = {Class. Quantum Grav.},
  volume        = {29},
  year          = {2012},
  pages         = {055007},
  eprint        = {1107.1675},
  archivePrefix = {arXiv},
  primaryClass  = {math.DG},
  doi           = {10.1088/0264-9381/29/5/055007},
  note          = {\href{https://doi.org/10.1088/0264-9381/29/5/055007}{doi:10.1088/0264-9381/29/5/055007}}
}

@article{FSlocal,
  author        = {Frauendiener, J{\"o}rg and Sparling, George A. J.},
  title         = {Local twistors and the conformal field equations},
  journal       = {J. Math. Phys.},
  volume        = {41},
  year          = {2000},
  pages         = {437--443},
  eprint        = {gr-qc/9907067},
  archivePrefix = {arXiv},
  doi           = {10.1063/1.533139},
  note          = {\href{https://doi.org/10.1063/1.533139}{doi:10.1063/1.533139}}
}

@article{ADM,
  author        = {Atiyah, Michael and Dunajski, Maciej and Mason, Lionel J.},
  title         = {Twistor theory at fifty: From contour integrals to twistor strings},
  journal       = {Proc. R. Soc. A},
  volume        = {473},
  year          = {2017},
  pages         = {20170530},
  eprint        = {1704.07464},
  archivePrefix = {arXiv},
  primaryClass  = {hep-th},
  doi           = {10.1098/rspa.2017.0530},
  note          = {\href{https://doi.org/10.1098/rspa.2017.0530}{doi:10.1098/rspa.2017.0530}}
}

\end{document}